\documentclass{aastex631}
\usepackage{hyperref}
\usepackage{tcolorbox}
\tcbuselibrary{breakable}

\usepackage{appendix}

\definecolor{newcolor}{RGB}{0,120,200}
\definecolor{basecolor}{RGB}{180,60,60}
\definecolor{codegray}{RGB}{245,245,245}

\newtcolorbox{llmreport}{
  colback=gray!5,
  colframe=gray!60,
  title=LLM-Generated Algorithmic Summary,
  fonttitle=\bfseries,
  breakable
}

\usepackage{bm}
\usepackage{amsmath}
\usepackage{ulem}
\usepackage{soul}
\usepackage{tikz}
\usetikzlibrary{arrows.meta, positioning, calc}

\begin{document}

\title{MadEvolve: LLM-Optimized BAO Reconstruction and Cosmological Constraints from DESI DR1
}

\author{Shihui Zang}
\affiliation{Department of Physics, University of Wisconsin--Madison, Madison, WI 53706, USA}
\author{Adrian E. Bayer}
\affiliation{The NSF AI Institute for Artificial Intelligence and Fundamental Interactions, Cambridge, MA 02139, USA}
\affiliation{Laboratory for Nuclear Science, Massachusetts Institute of Technology, Cambridge, MA 02139, USA}
\affiliation{Center for Astrophysics $|$ Harvard \& Smithsonian, 60 Garden Street, Cambridge, MA 02138, USA}
\affiliation{Perimeter Institute for Theoretical Physics, 31 Caroline Street North, Waterloo, Ontario N2L 2Y5, Canada}
\author{Moritz M\"unchmeyer}
\affiliation{Department of Physics, University of Wisconsin--Madison, Madison, WI 53706, USA}
\date{\today}

\begin{abstract}
We apply \emph{MadEvolve}, an evolutionary algorithm-search framework based on large language models (LLMs), to baryon acoustic oscillation (BAO) reconstruction.
Starting from standard BAO reconstruction, the search explores physically motivated modifications and discovers an algorithm, TWIST, that outperforms the human-designed baseline. TWIST replaces Gaussian smoothing with a Wiener-like filter, regularizes the selection function, adds a second-order tidal term, and solves for the displacement in two passes.
The search is run on cutsky mocks with realistic geometries. 
On independent mocks, the resulting reconstruction reduces the uncertainty on $\alpha_{\mathrm{iso}}$ by 8--11\% and on $\alpha_{\mathrm{AP}}$ by 10--14\%. 
On denser periodic simulations the reductions reach 25\%.
Applied to the publicly available DESI Data Release 1 (DR1) LRG sample, it tightens the constraints on $\alpha_{\mathrm{iso}}$ by up to 12\% and on $\alpha_{\mathrm{AP}}$ by up to 15\%.
When combined with CMB and supernova data, our BAO measurements reduce the preference for dynamical dark energy by 0.5$\sigma$, to 2.0--3.3$\sigma$ depending on the supernova sample, mostly due to shifts in the central BAO values. Moreover, combined with CMB data alone, the upper limit on the sum of neutrino masses loosens by 14\% due to lower $H_0r_d$ along the CMB degeneracy direction.
For comparison, we repeat the analysis with a neural reconstruction of the same sample.
These are, to our knowledge, the first cosmological parameter constraints from AI-based BAO reconstruction.
We also show that our discovered algorithm adapts easily to different redshifts and sky geometries and is physically interpretable, demonstrating the potential of LLM-guided algorithm discovery for precision cosmology.

\end{abstract}

\tableofcontents

\section{Introduction}

Over the past decades, successive generations of cosmological surveys \citep[e.g.][]{WMAP:2003elm, Planck:2018vyg, BOSS:2016wmc, eBOSS:2020yzd} have mapped the statistical properties of the Universe, from the cosmic microwave background to the large-scale distribution of galaxies, with unprecedented precision across cosmic time.
Ongoing and upcoming surveys, such as DESI \citep[][]{2016arXiv161100036D}, PFS \citep[][]{PFSTeam:2012fqu}, Rubin Observatory LSST \citep[][]{2009arXiv0912.0201L}, Euclid \citep[][]{EUCLID:2011zbd}, SPHEREx \citep[][]{SPHEREx:2014bgr}, SKA \citep[][]{Dewdney:2009tmd}, and Roman Space Telescope \citep[][]{Spergel:2013tha},
will further increase both the volume and complexity of cosmological data, resolving the cosmic density field in ever greater detail. 
These increasingly precise observations encode rich information about the physical processes that govern the origin and evolution of the Universe.

Extracting information from these data, however, requires continuous development of analysis algorithms that can accurately and efficiently model observational data.
This task becomes particularly challenging on nonlinear scales, where complex structure formation effects introduce substantial modeling difficulties.

A typical example is the detection of the BAO signal, which originates from sound waves in the tightly coupled photon--baryon plasma in the early Universe and provides a robust standard ruler for measuring the expansion history of the Universe. 
The BAO feature was first predicted by \citet[][]{Peebles:1970ag, Sunyaev:1970eu} and the signal was later detected using the SDSS \citep[][]{SDSS:2005xqv} and 2dFGRS \citep[][]{2dFGRS:2005yhx}. 
These early detections measured the BAO feature directly from the two-point function of the observed galaxy distribution.
As galaxy surveys increased in volume and number density, it became possible to further improve BAO measurements by partially reversing gravitational evolution.
Standard BAO reconstruction was introduced by \citet[][]{Eisenstein:2006nk}, using the Zel'dovich approximation to estimate the large-scale displacement field and shift galaxies back toward their initial positions.
This procedure sharpens the BAO feature and has become a standard post-processing step in modern galaxy two-point clustering analyses \citep[][]{BOSS:2016hvq, eBOSS:2020yzd, DESI:2024uvr, 2025PhRvD.112h3515A}.
Since then, several more advanced reconstruction methods have been developed to recover BAO information more efficiently beyond linear order, including iterative reconstruction \citep[][]{Schmittfull:2017uhh} and nonlinear reconstruction methods \citep[][]{Zhu:2016sjc, Shi:2017gqs}. 
More recently, field-level inference methods have attracted increasing attention because of their ability to model nonlinear dynamics beyond the standard perturbative reconstruction framework. 
These include explicit approaches based on forward modeling \citep[][]{Jasche2013, Seljak2017Optimal, Modi:2018cfi, Schmidt:2018bkr, Kostic:2022vok, Nguyen:2024yth, Doeser2024Emulator, Babic:2022dws, Babic:2024wph, Bayer:2022vid, Bayer:2023rmj, Bayer:2026zcr} and implicit approaches based on neural networks \citep[][]{Mao:2020vdp, Shallue:2022mhf, Chen:2023uup, Parker:2025mtg, Bayer:2026zcr, Parker:2026vfe, Zang:2026xor}.

Automating the development of BAO reconstruction algorithms could substantially accelerate the discovery of improved methods and provide a framework for tackling other cosmological problems.
Recent advances in LLM-driven evolutionary search are making such automation increasingly feasible \citep[][]{RomeraParedes2024FunSearch, 2025arXiv250613131N, 2025arXiv250919349T, 2025arXiv251014150A}.
By pairing a pre-trained LLM with an automated evaluator, FunSearch \citep[][]{RomeraParedes2024FunSearch} evolved single Python functions and found better algorithms than human-designed ones for several mathematical and algorithmic problems.
AlphaEvolve \citep[][]{2025arXiv250613131N} further extended this approach to entire codebases with multiple evaluation metrics.
It improved on the best known solutions to a range of mathematical problems, as well as on practical engineering tasks.
In cosmology, MadEvolve \citep[][]{li2026madevolve} adapted this approach with an emphasis on optimizing the free parameters of the evolved algorithms, and obtained substantial improvements over human-designed baselines in BAO reconstruction, 21cm foreground reconstruction, and effective baryonic modeling. 
These results suggest that LLM-based agents are becoming powerful tools for improving complex scientific algorithms.

Although MadEvolve has already been applied to a handful of cosmological algorithms, those searches were performed and evaluated on periodic simulation boxes in real space.
This setting lacks the observational effects of a real survey, such as redshift-space distortions, galaxy bias, survey masks, curved-sky geometry, spatially varying selection functions, and realistic tracer densities. 
It therefore remains an open question whether LLM-discovered algorithms can remain effective and robust in realistic survey configurations and ultimately when applied to real observational data. 
This motivates us to run the LLM-driven algorithm search on simulations with realistic survey geometry and to apply the discovered algorithm to real survey data.

In this work, we apply MadEvolve to BAO reconstruction for realistic galaxy survey data. 
Starting from the standard \texttt{IterativeFFT} reconstruction algorithm \citep[][]{Burden:2015pfa}, we use LLM-driven evolutionary search to discover explicit reconstruction algorithms that improve the recovery of the BAO signal. 
We validate the discovered algorithm on both periodic cubic simulations and cutsky mocks with realistic survey geometry, and then apply it to the publicly available DESI Data Release 1 LRG sample \citep[][]{DESI:2025fxa}. 
We perform BAO fitting on the reconstructed density field and demonstrate that the discovered algorithm improves BAO distance constraints relative to standard reconstruction.
We additionally derive, to our knowledge, the first cosmological parameter constraints from AI-based BAO reconstruction.

The paper is organized as follows.
We describe the setup of the algorithm search in Section~\ref{sec:methodology}. 
In Section~\ref{sec:dataset}, we introduce the data sets used for the algorithm search and validation, including periodic cubic simulations, realistic cutsky mocks, and galaxy survey data. 
The BAO fitting procedure is described in Section~\ref{sec:baofitting}. 
In Section~\ref{sec:results}, we present the evolutionary search and the discovered algorithm, TWIST, validate it on the mocks and simulations, apply it to the DESI DR1 data, and derive the cosmological constraints. 
Finally, we summarize the performance of TWIST and discuss prospects for future algorithm searches in Section~\ref{sec:discussion}.

\section{Methodology}
\label{sec:methodology}
In this section, we describe the setup of the evolutionary algorithm search used to develop our BAO reconstruction method. 
The search is powered by \emph{MadEvolve}\footnote{The code is publicly available at \href{https://madevolve.org/}{madevolve.org}.}, an LLM-driven evolutionary framework that explores algorithmic modifications and allows differentiable parameter optimization during the evolution process. 
We initialize the search from the widely used \texttt{IterativeFFT}\footnote{To distinguish it from the iterative reconstruction \citep[][]{Schmittfull:2017uhh}, here ``iterative'' refers to the iterations used to solve for the displacement field with redshift-space distortions along a varying line of sight.} reconstruction method \citep[][]{Burden:2015pfa} which implements standard reconstruction on curved sky with varying line-of-sight. 
To evaluate each candidate algorithm in terms of reconstruction quality, we design a metric based upon the Fisher information of BAO scales in Section~\ref{sec:eva_met}.

\subsection{MadEvolve}
\label{sec:madevolve}

The algorithmic search in this work is powered by \emph{MadEvolve}, a general-purpose framework for discovering scientific algorithms by combining LLMs with evolutionary search \citep[][]{li2026madevolve}. 
MadEvolve represents a candidate reconstruction algorithm as a program that is iteratively rewritten by an ensemble of LLMs, combining an outer evolutionary loop that explores discrete algorithmic structures with an inner gradient-based loop that tunes the continuous parameters of each proposed structure. We summarize its main components below and refer the reader to \citet{li2026madevolve} for a full description of the framework.

\paragraph{Evolutionary loop.}
Each iteration proceeds through six steps: (1) a parent program is sampled from a diverse population maintained in a program database; (2) a small number of high-performing or structurally distinct programs are retrieved as exemplars; (3) a prompt is assembled from the parent's code, its evaluation metrics, and the exemplars; (4) an LLM is queried to propose a code modification; (5) any continuous parameters introduced or exposed by the modification are optimized by the inner loop described below, prior to evaluation; and (6) the resulting candidate is scored and the population is updated. Population diversity is maintained through a MAP-Elites quality-diversity grid \citep[][]{Mouret2015MAPElites}, an island model of several independently evolving subpopulations connected by periodic migration, and a global archive of elite candidates.

\paragraph{Nested parameter optimization.}
An LLM-proposed modification often introduces new tunable parameters whose default values may not reflect the modification's true potential. 
Evaluating a candidate at arbitrary parameter values can therefore cause a genuinely useful structural change to be rejected. 
To avoid this, MadEvolve optimizes each candidate's continuous parameters \emph{before} fitness evaluation: for algorithms implemented differentiably in \texttt{JAX} \citep[][]{Bradbury2018JAX}, gradients of the evaluation metric with respect to the tunable parameters are computed via reverse-mode automatic differentiation and optimized with Adam \citep[][]{Kingma2014Adam}.
All reconstruction algorithms considered in this work are implemented differentiably.
This nested scheme ensures that fitness comparisons between candidates reflect each algorithm's best achievable performance rather than an arbitrary choice of parameters.

\paragraph{LLM ensemble selection.}
Rather than committing to a single LLM, MadEvolve queries an ensemble of frontier models and dynamically allocates queries among them using an upper-confidence-bound (UCB) bandit \citep[][]{Auer2002UCB},
\begin{equation}
    \mathrm{UCB}_i = \left( \bar{r}_i + c_t \sqrt{\ln N / n_i} \right) w_i \, ,
\end{equation}
where $\bar{r}_i$ is model $M_i$'s mean fitness improvement, $n_i$ its query count, $N$ the total number of queries so far, $c_t$ a decaying exploration coefficient, and $w_i$ a model weight. This routes a growing share of queries toward the models that have historically produced the most productive modifications, while continuing to explore under-sampled models. 

\subsection{Baseline algorithm: IterativeFFT reconstruction}
\label{sec:baseline}
Our baseline is \texttt{IterativeFFT} reconstruction \citep[][]{Burden:2015pfa}, a Fourier-space implementation of standard BAO reconstruction \citep[][]{Eisenstein:2006nk} that accounts for the local, varying line-of-sight of a realistic survey. 
The galaxy overdensity field is first smoothed with a Gaussian kernel $S(k) = \exp[-(k\Sigma_{\rm sm})^2/2]$ with smoothing scale $\Sigma_{\rm sm} = 15\,h^{-1}\mathrm{Mpc}$, and the displacement field $\bm{\Psi}$ is obtained by solving, for $n=3$ iterations,
\begin{equation}
    \nabla\cdot\bm{\Psi} + \frac{f}{b}\, \nabla \cdot (\bm{\Psi}\cdot\hat{\bm{r}})\, \hat{\bm{r}} = - \frac{\delta_g}{b},
    \label{eq:Zeldovich_approx}
\end{equation}
where $\bm{\Psi}$ is the displacement field, $f$ is the growth rate, $\hat{\bm{r}}$ is the local line-of-sight direction, $\delta_g$ is the galaxy overdensity field, and $b$ is the linear galaxy bias.
Each iteration re-estimates the redshift-space distortion (RSD) correction from the previous pass's $\bm{\Psi}$, using $\beta/(1+\beta)$ on the first pass and $\beta=f/b$ thereafter.

Once $\bm{\Psi}(\bm{x})$ has converged, both the galaxy and random catalogs are displaced by $-\bm{\Psi}-f(\bm{\Psi}\cdot\hat{\bm{r}})\,\hat{\bm{r}}$, following the \texttt{RecSym} convention \citep[][]{DESI:2024cru}.
From the shifted catalogs we compute the shifted galaxy overdensity field $\delta_d(\bm{x})$ and shifted random overdensity field $\delta_s(\bm{x})$, giving the reconstructed overdensity field
\begin{equation}
    \delta_{\mathrm{rec}}(\bm{x}) = \frac{\delta_d(\bm{x}) - \delta_s(\bm{x})}{b},
\end{equation}
which removes the bulk-flow displacement and sharpens the BAO feature.

We also tested whether an LLM coding agent can improve the subgrid CNN of \citet[][]{Parker:2025mtg}, and found only marginal gains, as detailed in Appendix~\ref{app:cnn}.
We therefore focus this work on improving upon and optimizing standard reconstruction.

\subsection{Evaluation metric}
\label{sec:eva_met}
We score each candidate algorithm by the amount of BAO information preserved in the reconstructed field.
To do so, we use the Fisher formalism to estimate the information content on the sound-horizon scale $s_0$ in the reconstructed power spectrum.
For simplicity, we treat the BAO scale as isotropic and do not separate the line-of-sight and transverse information.
Following \citet[][]{Seo:2007ns} and assuming a Gaussian likelihood for the power spectrum, the Fisher information on $\ln s_0$ is
\begin{equation}
    F_{\ln{s_0}} = V_{\mathrm{eff}}\int_{k_{\mathrm{min}}}^{k_{\mathrm{max}}} \left(\frac{\partial \ln P_{\delta_{\mathrm{rec}}}(k)}{\partial \ln{s_0}}\right)^2\frac{4\pi k^2 dk}{2(2\pi)^3},
\end{equation}
where $V_{\mathrm{eff}}$ is the effective survey volume and $k_{\mathrm{min}}$, $k_{\mathrm{max}}$ are the fitting range.
$P_{\delta_{\mathrm{rec}}}(k)$ is the power spectrum of the reconstructed field, related to the linear power spectrum via
\begin{equation}
    P_{\delta_{\mathrm{rec}}}(k) = \left( \frac{P_{\delta_{\mathrm{lin}}, \delta_{\mathrm{rec}}}(k)}{P_{\delta_{\mathrm{lin}}}(k)} \right)^2\left[ P_{\delta_{\mathrm{lin}}}(k) + N(k) \right],
\end{equation}
where $P_{\delta_{\mathrm{lin}}}$ is the linear power spectrum, $P_{\delta_{\mathrm{lin}}, \delta_{\mathrm{rec}}}$ the cross-power spectrum between the linear and reconstructed density fields, and $N(k)$ the noise term.
We further introduce the cross-correlation coefficient
\begin{equation}
    r(k) = \frac{P_{\delta_{\mathrm{lin}}, \delta_{\mathrm{rec}}}(k)}{\sqrt{P_{\delta_{\mathrm{lin}}}(k)P_{\delta_{\mathrm{rec}}}(k)}}.
\end{equation}
Substituting $P_{\delta_{\mathrm{rec}}}(k)$ from above into the definition of $r(k)$ gives \citep[][]{Parker:2025mtg}
\begin{equation}
    r^2(k) = \frac{P_{\delta_{\mathrm{lin}}}(k)}{P_{\delta_{\mathrm{lin}}}(k) + N(k)}.
\end{equation}
Thus $r^2(k)$ is the fraction of the reconstructed power at scale $k$ that is coherent with the true initial field.
Assuming the transfer function $P_{\delta_{\mathrm{lin}},\delta_{\mathrm{rec}}}/P_{\delta_{\mathrm{lin}}}$ and the noise $N(k)$ do not depend on $s_0$, the Fisher information reduces to
\begin{equation}
    F_{\ln{s_0}} = \frac{V_{\mathrm{eff}}}{(2\pi)^2}\int_{k_{\mathrm{min}}}^{k_{\mathrm{max}}}\left( \frac{\partial \ln P_{\delta_{\mathrm{lin}}}(k)}{\partial \ln{s_0}} \right)^2 r(k)^4\,k^2\,dk.
\end{equation}

Following \citet[][]{Seo:2007ns}, the BAO wiggle itself can be approximated by the spherical Bessel function $j_0(ks_0) = \sin(ks_0)/(ks_0)$, with Silk damping and residual nonlinear smoothing both entering as exponential suppression factors in Fourier space. Substituting this approximation for $\partial \ln P_{\delta_{\mathrm{lin}}}/\partial \ln s_0$ yields a closed form equivalent to the BAO Fisher analysis of \citet[][]{Modi:2018cfi, Parker:2025mtg}:
\begin{equation}
    F_{\ln s_0} = V_{\mathrm{eff}}A_0^2 \int_{k_{\mathrm{min}}}^{k_{\mathrm{max}}}e^{-2(k\Sigma_{\rm Silk})^{1.4}}r(k)^4 k^2 \left( \frac{P_{\delta_{\mathrm{lin}}}(0.2)}{P_{\delta_{\mathrm{lin}}}(k)}\right)^2 dk,
\end{equation}
where $A_0$ is a fit amplitude calibrated by matching this closed form to the exact numerical Fisher-matrix calculation \citep[][]{Seo:2007ns}, $\Sigma_{\rm Silk} \approx 7.76\,h^{-1}\mathrm{Mpc}$ is the effective Silk-damping scale, $P_{\delta_{\mathrm{lin}}}(0.2)$ is the linear power spectrum at the pivot scale $k=0.2\,h\,\mathrm{Mpc}^{-1}$.
Motivated by this approximation, we define our evaluation metric to follow the form of the Fisher information contained in the reconstructed field,
\begin{equation}
    \mathcal{O}^{\mathrm{Fisher}} = \sum_{\bm{k}_i} e^{-2(k_i \Sigma_{\rm Silk})^{1.4}}\,r(\bm{k}_i)^4 / P_{\delta_{\mathrm{lin}}}(k_i)^2 \, \Delta k_i.
\end{equation}
Note that in practice we use the correlation of each Fourier mode $r(\bm{k}_i) =  \mathrm{Re}\left[ \delta_{\mathrm{lin}}(\bm{k}_i)\delta^{\ast}_{\mathrm{rec}}(\bm{k}_i)\right]/ \sqrt{|\delta_{\mathrm{lin}}(\bm{k}_i)|^2|\delta_{\mathrm{rec}}(\bm{k}_i)|^2}$ in the evaluation metric.
Moreover, we also ran the search using the weighted Fourier-space mean squared error of \citet[][]{Parker:2025mtg} as the evaluation metric in place of $\mathcal{O}^{\mathrm{Fisher}}$.
The resulting algorithm performs comparably to the one found with $\mathcal{O}^{\mathrm{Fisher}}$ on the cutsky mocks, but improves only marginally on standard reconstruction on the cubic simulations.
We therefore adopt $\mathcal{O}^{\mathrm{Fisher}}$ as the evaluation metric throughout this work.

\subsection{Evolution configuration}
\label{sec:evo_config}
The search that produced TWIST ran for 101 generations\footnote{Our earlier searches with preliminary metrics ran for over 300 generations and improved by less than 1\% after generation 100. 
We therefore limited this search to about 100 generations.} under $\mathcal{O}^{\mathrm{Fisher}}$.
The LLM ensemble consists of \texttt{claude-opus-5}, \texttt{gpt-5.5}, and \texttt{gemini-3-flash-preview}.
Each candidate may include at most 15 tunable parameters.
The inner loop optimizes them with up to eight Adam iterations at a learning rate of 0.1 on two training mocks, and the candidate is then scored on four separate mocks.

\section{Dataset}
\label{sec:dataset}

We use three datasets to develop and validate the discovered reconstruction algorithm. 
We first evolve the reconstruction algorithm on six AbacusSummit cutsky mocks \citep[][]{Maksimova:2021ynf} that reproduce the DESI DR1 footprint, using only their NGC LRG1 catalogs, followed by the validation on the remaining held-out mocks. 
We then apply the same method to periodic cubic-box $N$-body simulations generated with \texttt{FastPM} \citep[][]{Feng:2016yhg, Bayer:2021xnv}, as an independent robustness test.
Finally, we apply the discovered algorithm to the publicly available DESI DR1 LRG sample \citep[][]{DESI:2025fxa}.

\subsection{DESI DR1 mocks}
To guide the evolutionary search and validate the discovered algorithm under realistic survey geometry, we use 25 AbacusSummit-based cutsky mocks \citep[][]{Maksimova:2021ynf} constructed to reproduce the DESI DR1 LRG footprint, redshift distribution, and observational systematics. 
We use the NGC catalogs at $0.4<z<0.6$ of six mocks to evolve the reconstruction algorithms with the evaluation metric introduced in Section~\ref{sec:eva_met}, holding out the remaining nineteen mocks to cross-validate the performance of the resulting algorithms on independent realizations.

To evaluate the discovered algorithms against the true initial density field on the curved sky, we additionally generate cutsky linear initial conditions using the \texttt{desi-cutsky-mock} pipeline\footnote{\url{https://github.com/cosmodesi/desi-cutsky-mock}}. 
For each mock phase, the pipeline applies the same lightcone-cutting and survey-geometry masking used to construct the corresponding galaxy cutsky mock directly to the simulation's stored linear density field, yielding initial conditions with the same footprint as the galaxy mock, which are used as the truth reference for our evaluation metrics.

\subsection{DESI-like cubic mocks}
We additionally use the LRG mocks of \citet[][]{Bayer:2026zcr} to validate the discovered algorithm in different cosmologies.
These LRG mock catalogs are generated in periodic cubic boxes with \texttt{FastPM} \citep[][]{Feng:2016yhg, Bayer:2021xnv}, a particle-mesh code that reproduces the large-scale clustering of a full $N$-body simulation at a fraction of the computational cost.
Each mock has a box length of $1\,h^{-1}\mathrm{Gpc}$, with $1024^3$ particles and a force grid twice the size of the particle grid. 
Simulations start at $z=9$ and are evolved with 40 time steps to $z=0.7$, approximately matching the effective redshift of the DESI LRG2 sample. 
Halos are identified with a Friends-of-Friends algorithm using a linking length of 0.2, at the fiducial cosmology $\Omega_{\mathrm{m}}=0.3175$, $\Omega_b=0.049$, $h=0.6711$, $n_s=0.9624$, $\sigma_8=0.834$, $\sum m_\nu=0$.
A second set of simulations with $\Omega_{\mathrm{m}}=0.29$ is used to test robustness to cosmology misspecification. 
Galaxies are populated onto the halos using the \citet[][]{Zheng:2005pw} halo occupation distribution model, with parameters calibrated for DESI by \citet[][]{Ding:2024gwt}.

\subsection{DESI DR1 data}
Finally we apply the discovered algorithm to the DESI Data Release 1 LRG sample \citep[][]{DESI:2025fxa}, which consists of 2{,}138{,}600 good redshifts over $5{,}840\,\mathrm{deg}^2$ in the range $0.4<z<1.1$, spanning both the North and South Galactic Caps. 
Following the DESI DR1 BAO analysis \citep[][]{DESI:2024uvr}, we split the sample into three disjoint redshift bins for clustering analysis: LRG1 ($0.4<z<0.6$, $N=506{,}905$, $z_{\mathrm{eff}}=0.51$), LRG2 ($0.6<z<0.8$, $N=771{,}875$, $z_{\mathrm{eff}}=0.71$), and LRG3 ($0.8<z<1.1$, $N=859{,}824$, $z_{\mathrm{eff}}=0.92$). 
Each galaxy and random point carries systematic weights that correct for imaging and fiber-assignment incompleteness, which we apply in both the reconstruction and the two-point clustering measurements.
In the clustering measurements, we additionally apply FKP weights \citep[][]{Feldman:1993ky}.

\section{BAO fitting}
\label{sec:baofitting}
\subsection{Two-point function}
Following \citet[][]{DESI:2024uvr}, we adopt the correlation function in the configuration space as our probe for the BAO measurement on cutsky mocks and DESI DR1 data.
We use the Landy--Szalay estimator via \texttt{pycorr}\footnote{\url{https://github.com/cosmodesi/pycorr}} for the correlation function, compressing the angular dependence into the monopole $\xi_0$ and quadrupole $\xi_2$ Legendre multipoles in both cases.
The correlation function multipoles are measured in bins of $\Delta s = 4\,h^{-1}\mathrm{Mpc}$, and $\xi_0$ and $\xi_2$ are fitted jointly over the range $48 < s < 152\,h^{-1}\mathrm{Mpc}$.

On cubic simulations, we instead use power spectrum multipoles $P_0(k)$ and $P_2(k)$ as the probe of BAO signal.
We measure them with \texttt{pypower}\footnote{\url{https://github.com/cosmodesi/pypower}} in linear bins of $\Delta k = 0.01\,h\,\mathrm{Mpc}^{-1}$, taking a fixed line of sight along the direction in which redshift-space distortions are imposed.
The two multipoles are fitted jointly over $0.02 < k < 0.3\,h\,\mathrm{Mpc}^{-1}$, the Fourier-space counterpart of the configuration-space range adopted in correlation functions.

\subsection{Covariance matrix}
For the BAO measurements on cutsky mocks and DESI DR1 data, we follow the DESI DR1 baseline and compute the covariance of the correlation function multipoles semi-analytically with \texttt{RascalC} \citep[][]{Rashkovetskyi:2024eik}.
\texttt{RascalC} estimates the Gaussian covariance by importance-sampling pairs, triplets, and quadruplets of points from the random catalogs of the DESI DR1 survey volume, so that the survey geometry enters the covariance directly. 
For the DR1 samples this estimator reproduces mock-based covariances at the few-percent level, and agrees with them to within $8\%$ on the projected BAO distance errors \citep[][]{Rashkovetskyi:2024eik, Forero-Sanchez:2024bjh}.
For the post-reconstruction measurements, we compute the covariance separately for standard reconstruction and TWIST (see Appendix~\ref{app:mock_scatter} for a check against the mock scatter).

For the cubic simulations, we instead estimate the covariance of the power spectrum multipoles numerically, from the scatter across 500 independent realizations.
Following the default implementation in \texttt{desilike}, we rescale the inverse covariance by the \citet[][]{Hartlap:2006kj} factor and propagate the noise in the estimated covariance to the parameter uncertainties following \citet[][]{Percival:2013sga}.

\subsection{BAO template}
We adopt the same BAO template as the DESI DR1 baseline analysis \citep[][]{DESI:2024uvr}, defined in Fourier space as
\begin{equation}
    P(k,\mu) = \mathcal{B}(k,\mu)\,P_{\mathrm{nw}}(k) + \mathcal{C}(k,\mu)\,P_{\mathrm{w}}(k),
\end{equation}
where $P_{\mathrm{nw}}$ and $P_{\mathrm{w}}$ are the smooth and oscillatory components of the linear power spectrum.
The two coefficients are defined by
\begin{align}
    \mathcal{B}(k,\mu) &= \big(b_1+f\mu^2\big)^2 \big(1+\tfrac{1}{2}k^2\mu^2\Sigma_s^2\big)^{-2}, \\
    \mathcal{C}(k,\mu) &= \big(b_1+f\mu^2\big)^2 \exp\!\left[-\tfrac{1}{2}k^2\big(\mu^2\Sigma_\parallel^2+(1-\mu^2)\Sigma_\perp^2\big)\right].
\end{align}
Here $b_1$ is the linear bias, $f$ is the growth rate, $\Sigma_s$ is the Finger-of-God scale, and $\Sigma_\parallel$, $\Sigma_\perp$ represent BAO damping scales along and across the line of sight.
We follow the \texttt{RecSym} convention for both standard reconstruction and the discovered reconstruction algorithm.
The Legendre multipoles of the model are
\begin{equation}
    P_\ell(k) = \frac{2\ell+1}{2}\int_{-1}^{1} d\mu\,\mathcal{L}_\ell(\mu)\,P(k,\mu) + \mathcal{D}_\ell(k),
\end{equation}
where $\mathcal{L}_\ell$ is the Legendre polynomial of order $\ell$, and $\mathcal{D}_\ell(k)$ is a piecewise cubic-spline broadband added to each multipole and marginalized over analytically to absorb the residual contributions.
For the cubic simulations these multipoles are fitted directly. 
For the cutsky mocks and DESI DR1 data we fit their Hankel transform
\begin{equation}
    \xi_\ell(s) = \frac{i^\ell}{2\pi^2} \int dk\, k^2\, j_\ell(ks)\, P_\ell(k),
\end{equation}
where $j_\ell$ is the spherical Bessel function of order $\ell$.
The BAO information is compressed into two dilation parameters $\alpha_\parallel$ and $\alpha_\perp$, which measure the line-of-sight and transverse distances in units of the sound horizon relative to the fiducial cosmology,
\begin{equation}
    \alpha_\parallel = \frac{D_H(z)/r_d}{\left[D_H(z)/r_d\right]^{\mathrm{fid}}}, \qquad
    \alpha_\perp = \frac{D_M(z)/r_d}{\left[D_M(z)/r_d\right]^{\mathrm{fid}}},
\end{equation}
where $D_H=c/H(z)$ is the Hubble distance, $D_M$ is the comoving angular diameter distance, and $r_d$ is the sound horizon at the drag epoch.
In this work, we report the constraints in terms of the isotropic dilation and the Alcock--Paczynski parameter, which are defined by
\begin{equation}
    \alpha_{\mathrm{iso}} = \alpha_\parallel^{1/3}\alpha_\perp^{2/3}, \qquad
    \alpha_{\mathrm{AP}} = \alpha_\parallel/\alpha_\perp.
\end{equation}
We adopt the Gaussian priors of the DESI DR1 analysis on the damping scales, $\Sigma_\parallel \sim \mathcal{N}(6, 2)$, $\Sigma_\perp \sim \mathcal{N}(3, 1)$, and $\Sigma_s \sim \mathcal{N}(2, 2)$ in $h^{-1}\mathrm{Mpc}$, for both standard reconstruction and TWIST, and verify in Appendix~\ref{app:prior} that they are appropriate for TWIST.
This BAO fitting scheme is implemented by \texttt{desilike}\footnote{\url{https://github.com/cosmodesi/desilike}}.

\section{Results}
\label{sec:results}

In this section, we first present the evolutionary search and the discovered algorithm, TWIST.
We then validate TWIST on the cutsky mocks and the cubic simulations, apply it to the DESI DR1 LRG sample, and use the resulting BAO measurements to constrain cosmology.

\subsection{Evolution results}

\begin{figure}
    \centering
    \includegraphics[width=0.9\linewidth]{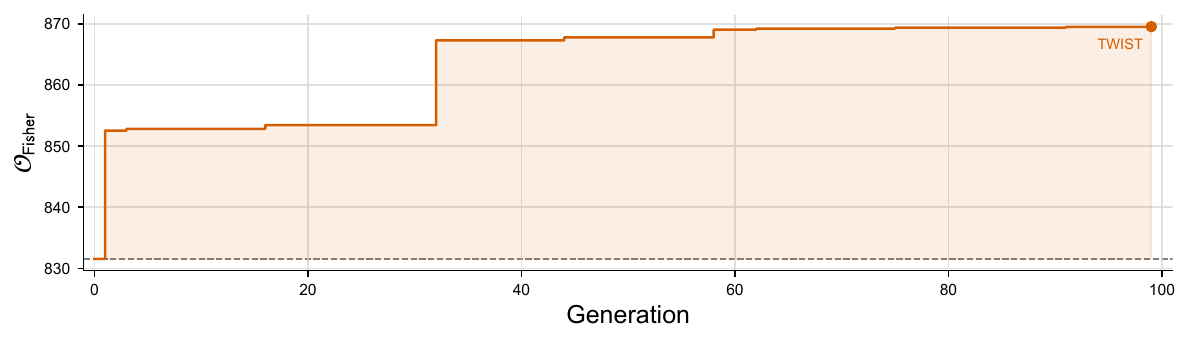}
    \caption{Best $\mathcal{O}^{\mathrm{Fisher}}$ score until each generation of the evolutionary search. 
    The dashed line represents the standard reconstruction baseline. 
    The orange point marks TWIST.
    }
    \label{fig:twist_evolution}
\end{figure}

Figure~\ref{fig:twist_evolution} shows the best $\mathcal{O}^{\mathrm{Fisher}}$ score reached up to each generation of the search.
Most of the gain comes in two jumps, which together account for 94\% of the final improvement.
The first generation replaces the Gaussian filter of standard reconstruction with a Wiener--Lorentzian filter and adds a floor to the denominator of the overdensity estimate.
Generation 31 gives this denominator its own smoothing scale.
Later generations add the tidal correction and further tune the smoothing scales, which yield only marginal improvements.
The final program improves $\mathcal{O}^{\mathrm{Fisher}}$ by $4.6\%$ over the baseline.
Because $r(\bm{k}_i)$ is evaluated mode by mode, it equals the cosine of the phase difference between the two fields, so even uncorrelated, noise-dominated modes contribute $\langle r^4\rangle = 3/8$, which compresses relative changes in $\mathcal{O}^{\mathrm{Fisher}}$.
With $r(k)$ averaged in $k$ bins instead, the same Fisher expression forecasts a reduction of about 10\% in the uncertainty on the BAO scale in LRG1.

This search ran for 9.2 hours on a single NVIDIA RTX 3090 GPU, and the LLM queries cost about \$48 in total.
Two generations returned no program, leaving 99 programs.
The UCB bandit allocated 44, 28, and 27 queries to \texttt{claude-opus-5}, \texttt{gpt-5.5}, and \texttt{gemini-3-flash-preview}, which produced valid programs in 61\%, 54\%, and 37\% of cases.
\texttt{claude-opus-5} produced both jumps and accounted for about 80\% of the LLM cost, while all three models contributed to the lineage of TWIST.

\label{sec:twist}
We refer to the final program, marked in Figure~\ref{fig:twist_evolution}, as TWIST, short for Two-pass Wiener--Lorentzian Iterative Second-order Tidal reconstruction.
TWIST retains the iterative RSD removal and the \texttt{RecSym} shift of both galaxies and randoms described in Section~\ref{sec:baseline}.
Here we briefly introduce the major features of TWIST.

\paragraph{Decoupled overdensity estimate.}
Let $D(\bm{x})$ and $R(\bm{x})$ be the weighted galaxy and random densities painted on the mesh, and $\alpha$ the ratio of their total weights.
Standard reconstruction smooths both with the same Gaussian kernel $S(k)$ and estimates the galaxy overdensity as \citep[][]{DESI:2024cru}
\begin{equation}
    \delta_g(\bm{x}) = \frac{\left[S * (D - \alpha R)\right](\bm{x})}{\alpha\,\left[S * R\right](\bm{x})},
    \label{eq:std_delta}
\end{equation}
where $*$ denotes convolution.
TWIST smooths the numerator and the denominator with different kernels,
\begin{equation}
    \delta_g(\bm{x}) = \frac{\left[W * (D - \alpha R)\right](\bm{x})}{\alpha\,R_{\rm sel}(\bm{x})}.
    \label{eq:twist_delta}
\end{equation}
The numerator kernel multiplies the Gaussian by a Lorentzian-type roll-off,
\begin{equation}
    W(k) = \frac{S(k)}{1+(k/k_w)^{p}}, \qquad S(k) = e^{-(k\Sigma_{\rm sm})^2/2},
    \label{eq:twist_filter}
\end{equation}
with turnover scale $k_w$ and index $p$.
We call $W$ the Wiener--Lorentzian filter.
This roll-off has the form of a Wiener filter, $P/(P+N)$, for a power-law signal $P\propto k^{-p}$ against white shot noise $N$, with $k_w$ the scale at which the two are equal. 
Wiener-type estimates of the density field have been used in reconstruction before \citep[][]{Zaroubi:1994mx, Padmanabhan:2012hf, Cohn:2015ljb}.
Its smoothing scale $\Sigma_{\rm sm}$ is tuned rather than fixed at $15\,h^{-1}\mathrm{Mpc}$.
The denominator traces the survey selection function.
It is built from the random density smoothed on its own scale $\Sigma_{\rm sel}$, $\tilde{R} = S_{\rm sel} * R$ with $S_{\rm sel}(k) = e^{-(k\Sigma_{\rm sel})^2/2}$, by adding a constant floor,
\begin{equation}
    R_{\rm sel} = \frac{\tilde{R} + \epsilon\,\langle\tilde{R}\rangle}{1+\epsilon},
    \qquad
    \langle\tilde{R}\rangle = \frac{\sum \tilde{R}^2}{\sum \tilde{R}},
    \label{eq:twist_sel}
\end{equation}
where the sums run over mesh cells.
The floor bounds $1/R_{\rm sel}$ near the survey edges and in regions of low completeness, and $\epsilon=0$ recovers $R_{\rm sel} = \tilde{R}$.
Equivalently, the floor multiplies the overdensity by $\tilde{R}/(\tilde{R}+\epsilon\langle\tilde{R}\rangle)$.
This weights the density fluctuation by the FKP weight $1/(1+\bar{n}P_0)$ \citep[][]{Feldman:1993ky}, with $P_0 = 1/(\epsilon\,\alpha\langle\tilde{R}\rangle)$.
For $\epsilon=0.151$ and the number densities of the DESI DR1 LRG sample, this corresponds to $P_0\approx(1.6$--$2.7)\times10^{4}\,h^{-3}\mathrm{Mpc}^3$, comparable to the $P_0=10^{4}\,h^{-3}\mathrm{Mpc}^3$ of the FKP weights in our clustering measurements.

\paragraph{Second-order tidal correction.}
After RSD removal, standard reconstruction obtains the displacement from the potential $\phi$ as \citep[][]{DESI:2024cru}
\begin{equation}
    \nabla^2\phi = \frac{\delta_g}{b}, \qquad \bm{\Psi} = -\nabla\phi.
    \label{eq:std_psi}
\end{equation}
TWIST subtracts a quadratic tidal term from the source and rescales the displacement,
\begin{equation}
    \nabla^2\tilde{\phi} = \frac{\delta_g}{b} - c_{\rm t}\,s_2, \qquad \bm{\Psi} = -A\,\nabla\tilde{\phi},
    \label{eq:twist_psi}
\end{equation}
where the amplitude $A$ and the strength $c_{\rm t}$ are tunable and take separate values in the two passes.
The tidal term $s_2$ is the second principal invariant of the tidal tensor of the smoothed potential $\bar{\phi} = S_{\rm t} * \phi$,
\begin{equation}
    s_2 = \sum_{i<j}\left[\bar{\phi}_{,ii}\,\bar{\phi}_{,jj} - \left(\bar{\phi}_{,ij}\right)^2\right], \qquad S_{\rm t}(k) = e^{-(k\Sigma_{\rm t})^2/2},
    \label{eq:twist_s2}
\end{equation}
where commas denote spatial derivatives and $\Sigma_{\rm t}$ is shared by the two passes.
Equation~(\ref{eq:twist_s2}) has the same form as the source of the second-order displacement in Lagrangian perturbation theory \citep[][]{Bouchet:1994xp, Scoccimarro:1997gr}.
\citet[][]{Seo:2009fp} replaced the Zel'dovich approximation with second-order Lagrangian perturbation theory in reconstruction and found little improvement.

\paragraph{Two-pass fixed-point solve.}
The Lagrangian position $\bm{q}$ of a galaxy observed at $\bm{x}_0$ satisfies $\bm{q} = \bm{x}_0 - \bm{\Psi}(\bm{q})$.
Standard reconstruction evaluates the displacement at the observed position, $\bm{q} \simeq \bm{x}_0 - \bm{\Psi}(\bm{x}_0)$.
TWIST instead solves for the displacement twice.
The first pass computes $\bm{\Psi}_1$ from the observed catalogs with $\Sigma_{{\rm sm},1}$, $k_{w,1}$, $A_1$, and $c_{{\rm t},1}$, and shifts every galaxy and random to
\begin{equation}
    \bm{x}_1 = \bm{x}_0 - \bm{\Psi}_1(\bm{x}_0).
    \label{eq:twist_pass1}
\end{equation}
The second pass paints the shifted catalogs into the numerator of Equation~(\ref{eq:twist_delta}) and keeps the denominator of the first pass, which is built from the unshifted randoms.
It then repeats the filtering, the RSD removal, and the tidal correction with $\Sigma_{{\rm sm},2}$, $k_{w,2}$, $A_2$, and $c_{{\rm t},2}$ to obtain $\bm{\Psi}_2$, which is evaluated at $\bm{x}_1$.
The final position is a weighted average of the two estimates,
\begin{equation}
    \bm{x}_{\rm rec} = (1-w)\,\bm{x}_1 + w\left[\bm{x}_0 - \bm{\Psi}_2(\bm{x}_1)\right].
    \label{eq:twist_relax}
\end{equation}
The term in brackets has the same form as the previous estimate $\bm{x}_0 - \bm{\Psi}(\bm{x}_0)$, but evaluates the displacement at $\bm{x}_1$.
The weight $w$ controls the size of this step. 
Setting $w=0$ recovers the single-pass result, and $w=1$ takes the full fixed-point step.
This is similar to iterative reconstruction \citep[][]{Schmittfull:2017uhh}, in which the displacement is re-estimated from tracers that have already been moved toward their Lagrangian positions.
TWIST takes only two such steps, and its second pass estimates the total displacement field rather than a correction to the first iteration.
The weighted average in Equation~(\ref{eq:twist_relax}) is similar to the update in the iterative scheme of \citet[][]{Hada:2018fde}, who mix each new estimate of the linear density with the previous one using weights of 0.3 and 0.5. Iterative, self-consistent solutions for the initial field based on Lagrangian perturbation theory go back to \citet[][]{Monaco:1999ps}.

The values of all TWIST parameters are listed in Table~\ref{tab:twist_params}.

\subsection{Validation on cutsky mocks}
\begin{figure}
    \centering
    \includegraphics[width=0.5\linewidth]{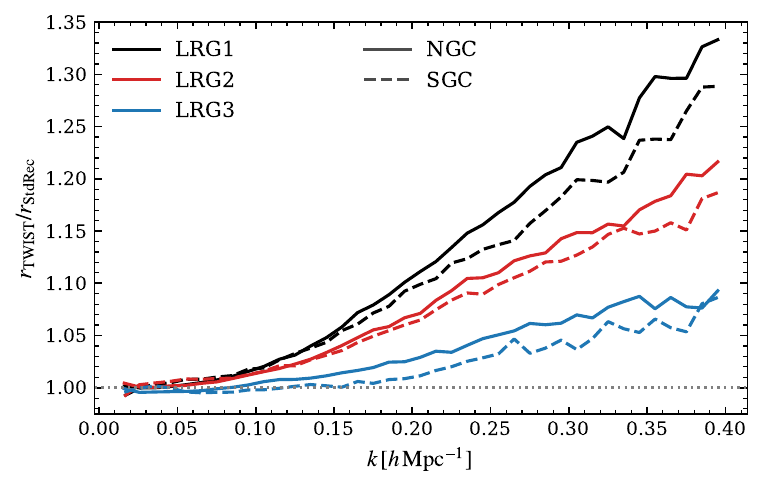}
    \caption{Ratio of the cross-correlation coefficient $r(k)$ with the initial conditions after TWIST to that after standard reconstruction, averaged over nine held-out cutsky mocks.
    Colors show the three LRG redshift bins, and solid and dashed lines show the NGC and SGC.}
    \label{fig:Geometry}
\end{figure}

Figure~\ref{fig:Geometry} shows the cross-correlation coefficient $r(k)$ between the reconstructed and initial fields on nine held-out mocks with different geometries and redshifts.
Although the evolution is run on the NGC LRG1 catalogs, TWIST improves on standard reconstruction in all LRG catalogs without any parameter tuning, with the relative improvement decreasing toward higher redshift.
This decreasing performance on higher redshift bins could result from two effects.
First, the LRG catalogs at higher redshift are less nonlinear and have higher shot noise, which leaves less room for TWIST to improve over standard reconstruction.
Second, TWIST is tuned on the NGC LRG1 catalogs, so its parameters may be suboptimal at higher redshift.

\begin{figure}
    \centering
    \includegraphics[width=\linewidth]{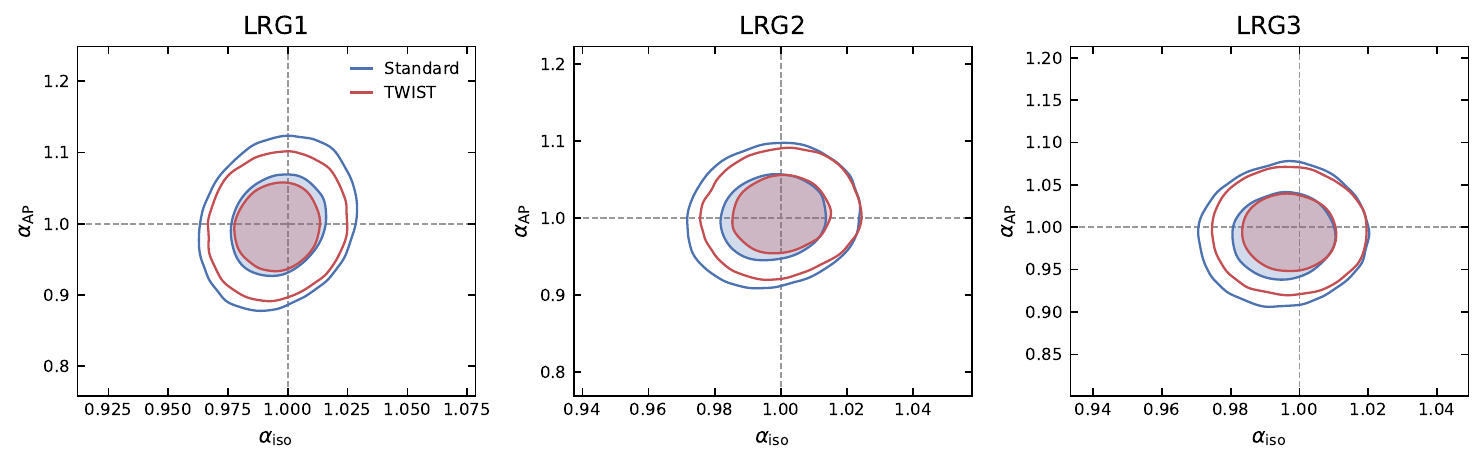}
    \caption{68\% and 95\% confidence-level contours on the BAO dilation parameters $\alpha_{\mathrm{iso}}$ and $\alpha_{\mathrm{AP}}$, fit to the averaged correlation function of 19 held-out AbacusSummit cutsky mocks in the three LRG redshift bins after standard reconstruction (blue) and after TWIST (red). Dashed lines mark the fiducial value $\alpha_{\mathrm{iso}}=\alpha_{\mathrm{AP}}=1$.
    }
    \label{fig:Contour_mock}
\end{figure}

Figure~\ref{fig:Contour_mock} and Table~\ref{tab:vali_fitting_mocks} show the BAO dilation parameters fitted to the cutsky mocks.
In all three redshift bins, the TWIST values of $\alpha_{\mathrm{iso}}$ and $\alpha_{\mathrm{AP}}$ agree with those of standard reconstruction.
Both methods recover the fiducial values, with $\alpha_{\mathrm{iso}}$ within 0.5\% and $\alpha_{\mathrm{AP}}$ within 1\% of unity, which is within about $2\sigma$ of the statistical uncertainty of the 19-mock average.
TWIST also tightens the constraints.
Relative to standard reconstruction, it reduces the uncertainty on $\alpha_{\mathrm{iso}}$ by 11\%, 8\%, and 8\% in LRG1, LRG2, and LRG3, and the uncertainty on $\alpha_{\mathrm{AP}}$ by 14\%, 10\%, and 11\%.

We additionally test whether retuning the parameters for all redshift bins improves TWIST further.
Starting from the values in Table~\ref{tab:twist_params}, we run 100 Adam steps on the full LRG sample in the NGC of the two training mocks.
We reconstruct the 19 held-out mocks used above with the retuned parameters and repeat the BAO fits.
Relative to the original parameters, the reduction of the uncertainty on $\alpha_{\mathrm{iso}}$ changes by $-0.1$, $+1.9$, and $-1.5$ percentage points in LRG1, LRG2, and LRG3.
We therefore keep the parameters found by the search on LRG1.

\begin{table*}[t]
\centering
\caption{\label{tab:vali_fitting_mocks}
Posterior mean and standard deviation of the BAO dilation parameters for standard reconstruction and TWIST, averaged over 19 mock realizations.
$\Delta\sigma$ is the reduction of the uncertainty with TWIST relative to standard reconstruction.}
\begin{ruledtabular}
\begin{tabular}{llcccc}
Bin & Method & $\alpha_{\mathrm{iso}}$ & $\alpha_{\mathrm{AP}}$ & $\Delta\sigma_{\alpha_{\mathrm{iso}}}$ & $\Delta\sigma_{\alpha_{\mathrm{AP}}}$\\
\hline
LRG1 & Standard & $0.9959 \pm 0.0133$ & $0.9994 \pm 0.0491$ & --- & --- \\
     & TWIST    & $0.9955 \pm 0.0119$ & $0.9964 \pm 0.0423$ & $11\%$ & $14\%$ \\
LRG2 & Standard & $0.9977 \pm 0.0106$ & $1.0017 \pm 0.0381$ & --- & --- \\
     & TWIST    & $1.0000 \pm 0.0098$ & $1.0054 \pm 0.0343$ & $8\%$ & $10\%$ \\
LRG3 & Standard & $0.9953 \pm 0.0100$ & $0.9904 \pm 0.0345$ & --- & --- \\
     & TWIST    & $0.9970 \pm 0.0092$ & $0.9945 \pm 0.0308$ & $8\%$ & $11\%$ \\
\end{tabular}
\end{ruledtabular}
\end{table*}

\subsection{Validation on cubic simulations}
\label{sec:cubic}

\begin{figure}
    \centering
    \includegraphics[width=0.9\linewidth]{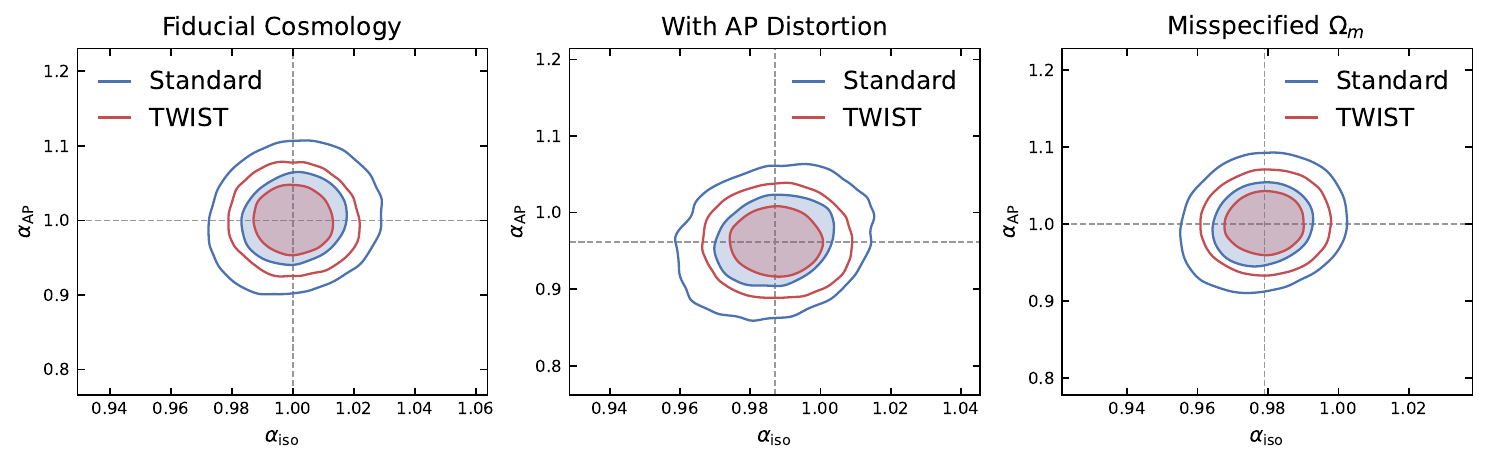}
    \caption{68\% and 95\% confidence-level contours on $\alpha_{\mathrm{iso}}$ and $\alpha_{\mathrm{AP}}$ from the power spectrum multipoles averaged over 500 cubic simulations, after standard reconstruction and after TWIST.
    Left: fiducial cosmology.
    Middle: with AP distortion.
    Right: with misspecified $\Omega_{\mathrm{m}}$.}
    \label{fig:Contour_ReconB}
\end{figure}

Figure~\ref{fig:Contour_ReconB} shows the BAO fits to 500 cubic simulations of \citet[][]{Bayer:2026zcr} in terms of $\alpha_{\mathrm{iso}}$ and $\alpha_{\mathrm{AP}}$.
The left panel shows the fits in the fiducial cosmology of the simulations.
The middle panel introduces an AP distortion, stretching the observed galaxy positions along the line of sight by a factor $1+10/256$, which corresponds to $\alpha_{\mathrm{iso}} \approx 0.987$ and $\alpha_{\mathrm{AP}} \approx 0.962$.
The right panel fits simulations with $\Omega_{\mathrm{m}} = 0.29$ in the fiducial cosmology with $\Omega_{\mathrm{m}} = 0.3175$.
Without an AP distortion, this rescales the BAO scale isotropically through $r_d$, giving $\alpha_{\mathrm{iso}} \approx 0.979$ and $\alpha_{\mathrm{AP}} = 1$.
In all three cases, TWIST recovers the expected dilation parameters and tightens the constraints, without retuning any of its parameters for these configurations.
In the fiducial case, it reduces the uncertainty on $\alpha_{\mathrm{iso}}$ by 24\% and on $\alpha_{\mathrm{AP}}$ by 25\% relative to standard reconstruction, with the AP distortion by 23\% and 25\%, and with the misspecified $\Omega_{\mathrm{m}}$ by 21\% and 24\%.
Fitting each simulation individually, we verify in Appendix~\ref{app:coverage} that the uncertainties from both reconstructions are statistically calibrated in all three cases.

The improvement from TWIST on the cubic simulations is roughly twice that on the cutsky mocks.
Unlike the cutsky mocks, the cubic simulations have no survey boundaries, and their galaxy number density of $1.2\times10^{-3}\,h^{3}\mathrm{Mpc}^{-3}$ is higher than that of the DR1 LRG sample.
This suggests that TWIST may yield larger gains in future DESI data releases, in which higher completeness will increase the effective number density of the sample.

\citet{Bayer:2026zcr} performed a BAO measurement after field-level reconstruction on these mocks. They found that explicit field-level inference reduces the uncertainties on $\alpha_{\mathrm{iso}}$ and $\alpha_{\mathrm{AP}}$ by 17\% and 15\% relative to standard reconstruction, and implicit inference with a CNN-based neural network by 28\%.
TWIST, which simply shifts the catalogs, thus recovers much of the gain of the neural approach.

\subsection{DESI DR1 BAO measurement}
\label{sec:dr1}
\begin{figure}
    \centering
    \includegraphics[width=\linewidth]{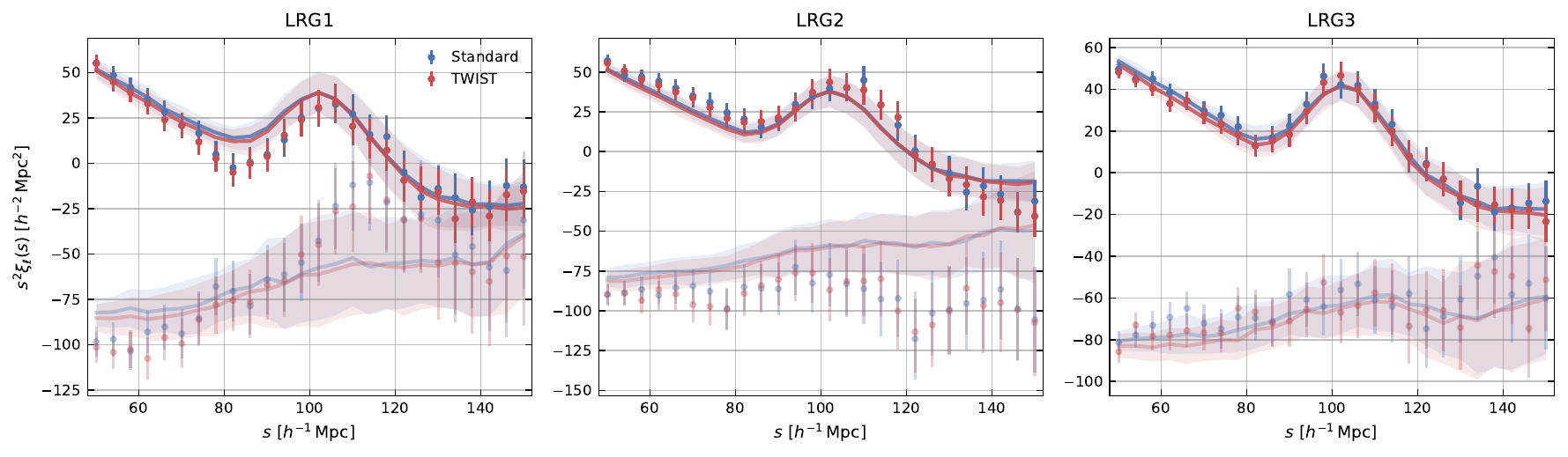}
    \caption{Post-reconstruction correlation function multipoles measured from the DESI DR1 LRG sample. 
    Panels show the LRG1, LRG2, and LRG3 bins, and each panel shows the monopole (upper curves) and the quadrupole (lower curves).
    Blue and red points are the DESI DR1 measurements after standard reconstruction and after TWIST.
    The curves and shaded bands show the mean and standard deviation across mock realizations.
    }
    \label{fig:Corr}
\end{figure}

\begin{figure}
    \centering
    \includegraphics[width=\linewidth]{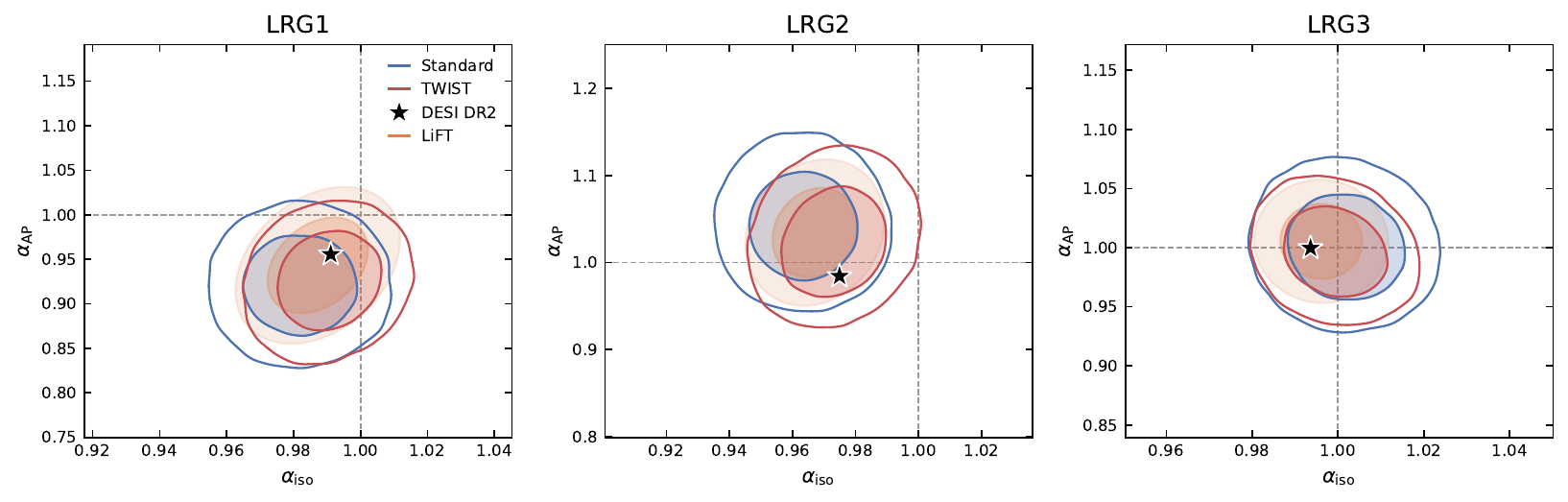}
    \caption{68\% and 95\% confidence-level contours on the BAO dilation parameters $\alpha_{\mathrm{iso}}$ and $\alpha_{\mathrm{AP}}$, fit to the DESI DR1 LRG correlation functions in the three redshift bins after standard reconstruction (blue) and after TWIST (red). The orange contours show the LiFT reconstruction of \citet[][]{Parker:2026vfe}, and stars mark the DESI DR2 measurements \citep[][]{2025PhRvD.112h3515A}. Dashed lines mark the fiducial value $\alpha_{\mathrm{iso}}=\alpha_{\mathrm{AP}}=1$.
    }
    \label{fig:Contour_data}
\end{figure}

We apply TWIST to the DESI DR1 LRG sample with the same parameters as for the mocks, and compare it with standard reconstruction run on the same catalogs.
Figure~\ref{fig:Corr} shows the post-reconstruction correlation function multipoles in the three redshift bins, together with the mean and scatter of the mocks.
Figure~\ref{fig:Contour_data} and Table~\ref{tab:vali_fitting_data} show the resulting constraints on $\alpha_{\mathrm{iso}}$ and $\alpha_{\mathrm{AP}}$.
In all three bins, the TWIST central values agree with those of standard reconstruction within $1\sigma$.
TWIST nevertheless shifts $\alpha_{\mathrm{iso}}$ upward by $0.76\sigma$ in LRG1 and $0.84\sigma$ in LRG2, where $\sigma$ is the uncertainty from standard reconstruction.
Shifts of this size are consistent with the scatter between the two methods: across the 25 mocks, the standard deviation of $\alpha_{\mathrm{iso}}^{\rm TWIST}-\alpha_{\mathrm{iso}}^{\rm std}$ is about $1.0\sigma$ and $0.6\sigma$ in LRG1 and LRG2, respectively.
Specifically, TWIST reduces the uncertainty on $\alpha_{\mathrm{iso}}$ by 8\%, 2\%, and 12\% in LRG1, LRG2, and LRG3. The uncertainty on $\alpha_{\mathrm{AP}}$ decreases by 2\% in LRG1 and 15\% in LRG3, and increases by 2\% in LRG2.
Compared to the cutsky mocks, the improvement is not uniform across the three redshift bins.
To assess whether this variation is due to statistical fluctuations or overfitting, we fit the 25 cutsky mocks individually and find that the results are consistent with the expected realization-to-realization scatter.
Details are given in Appendix~\ref{app:mock_scatter}.
DR1 is the least complete DESI data release, and the analysis in Section~\ref{sec:cubic} suggests that TWIST will gain more as the number density of the sample increases in later releases.
For comparison, Figure~\ref{fig:Contour_data} also shows the neural-network reconstruction LiFT \citep[][]{Parker:2026vfe}, which uses a transformer to reconstruct the linear density field, and was applied to the same DR1 LRG sample to measure the BAO and to build a constrained realization of the survey volume \citep[][]{Bayer:2026iuq}.
For LiFT, we take $\alpha_{\mathrm{iso}}$, $\alpha_{\mathrm{AP}}$, and their uncertainties from Table~1 of \citet[][]{Parker:2026vfe}, and the correlation coefficients between $\alpha_\parallel$ and $\alpha_\perp$ from their text.
Compared with LiFT, TWIST yields comparable marginalized constraints on the $\alpha$ parameters in LRG1 and weaker ones in LRG2 and LRG3.
The figure also shows the DESI DR2 measurements \citep[][]{2025PhRvD.112h3515A}, which include the DR1 sample. The TWIST results agree with them in all three bins, and in LRG1 and LRG2 the TWIST values of $\alpha_{\mathrm{iso}}$ lie within $0.2\sigma$ of the DR2 values.

\begin{table*}[t]
\centering
\caption{\label{tab:vali_fitting_data}
Posterior mean and standard deviation of the BAO dilation parameters, and goodness of fit, for standard reconstruction and TWIST applied to the DESI DR1 LRG sample.
$\Delta\sigma$ is defined as in Table~\ref{tab:vali_fitting_mocks}.}
\begin{ruledtabular}
\begin{tabular}{lccccccccc}
& \multicolumn{2}{c}{LRG1}  & \multicolumn{2}{c}{LRG2} & \multicolumn{2}{c}{LRG3}\\
& Standard & TWIST  & Standard & TWIST  & Standard & TWIST\\
\hline
$\alpha_{\mathrm{iso}}$
& $0.9818 \pm 0.0113$ & $0.9904 \pm 0.0103$
& $0.9634 \pm 0.0114$ & $0.9730 \pm 0.0111$
& $1.0017 \pm 0.0091$ & $0.9992 \pm 0.0080$\\

$\alpha_{\mathrm{AP}}$
& $0.9214 \pm 0.0379$ & $0.9258 \pm 0.0372$
& $1.0433 \pm 0.0419$ & $1.0252 \pm 0.0426$
& $1.0011 \pm 0.0301$ & $0.9966 \pm 0.0256$\\

$\Delta\sigma_{\alpha_{\mathrm{iso}}}$
& \multicolumn{2}{c}{$8\%$}
& \multicolumn{2}{c}{$2\%$}
& \multicolumn{2}{c}{$12\%$}\\

$\Delta\sigma_{\alpha_{\mathrm{AP}}}$
& \multicolumn{2}{c}{$2\%$}
& \multicolumn{2}{c}{$-2\%$}
& \multicolumn{2}{c}{$15\%$}\\

$\chi^2/\mathrm{d.o.f.}$ 
& $36.09/39$ & $38.30/39$
& $53.57/39$ & $41.50/39$
& $35.78/39$ & $43.50/39$\\
\end{tabular}
\end{ruledtabular}
\end{table*}

\subsection{Dark energy constraints}
\label{sec:cosmo}
One key science motivation for improving BAO reconstruction is to better understand dark energy. DESI BAO, combined with CMB and supernova data, prefers dynamical dark energy over the $\Lambda$CDM model \citep[][]{DESI:2024mwx}.
In this section, we combine our BAO measurements with the CMB data from \textit{Planck} \citep[][]{Planck:2018vyg, Rosenberg:2022sdy} and ACT DR6 lensing \citep[][]{ACT:2023kun}, and, in turn, with each of three supernova samples: Pantheon+ \citep[][]{Brout:2022vxf}, Union3 \citep[][]{Rubin:2023jdq}, and DES Y5 \citep[][]{DES:2024jxu}, following \citet[][]{DESI:2024mwx}.
We replace the DESI DR1 BAO measurements in LRG1 and LRG2\footnote{We do not replace LRG3, since the DESI DR1 analysis combines the LRGs at $0.8<z<1.1$ with the ELGs in the same redshift range into a single LRG+ELG measurement.} with those from TWIST\footnote{Our LRG measurements use version v1.5 of the DESI DR1 large-scale structure catalogs.} and keep all other BAO measurements of the DESI DR1 analysis \citep[][]{DESI:2024uvr}.
For comparison, we also replace the same two measurements with those from our standard reconstruction and from LiFT \citep[][]{Parker:2026vfe}.

Specifically, each of the two LRG measurements enters the likelihood as a Gaussian in $D_M/r_d$ and $D_H/r_d$ at the effective redshift of the DESI DR1 analysis, $z_{\mathrm{eff}}=0.510$ for LRG1 and $0.706$ for LRG2.
For our standard reconstruction and TWIST, the mean and covariance are taken from the posterior of our BAO fits.
For LiFT, they are converted from the published values.
We sample the posterior with the Metropolis--Hastings sampler in \texttt{Cobaya} \citep[][]{Torrado:2020dgo, Lewis:2002ah, Lewis:2013hha}, using \texttt{CAMB} \citep[][]{Lewis:1999bs} and the same priors as \citet[][]{DESI:2024mwx}.
We run the chains until the Gelman--Rubin statistic satisfies $R-1<0.01$.

\begin{figure}
    \centering
    \includegraphics[width=0.8\linewidth]{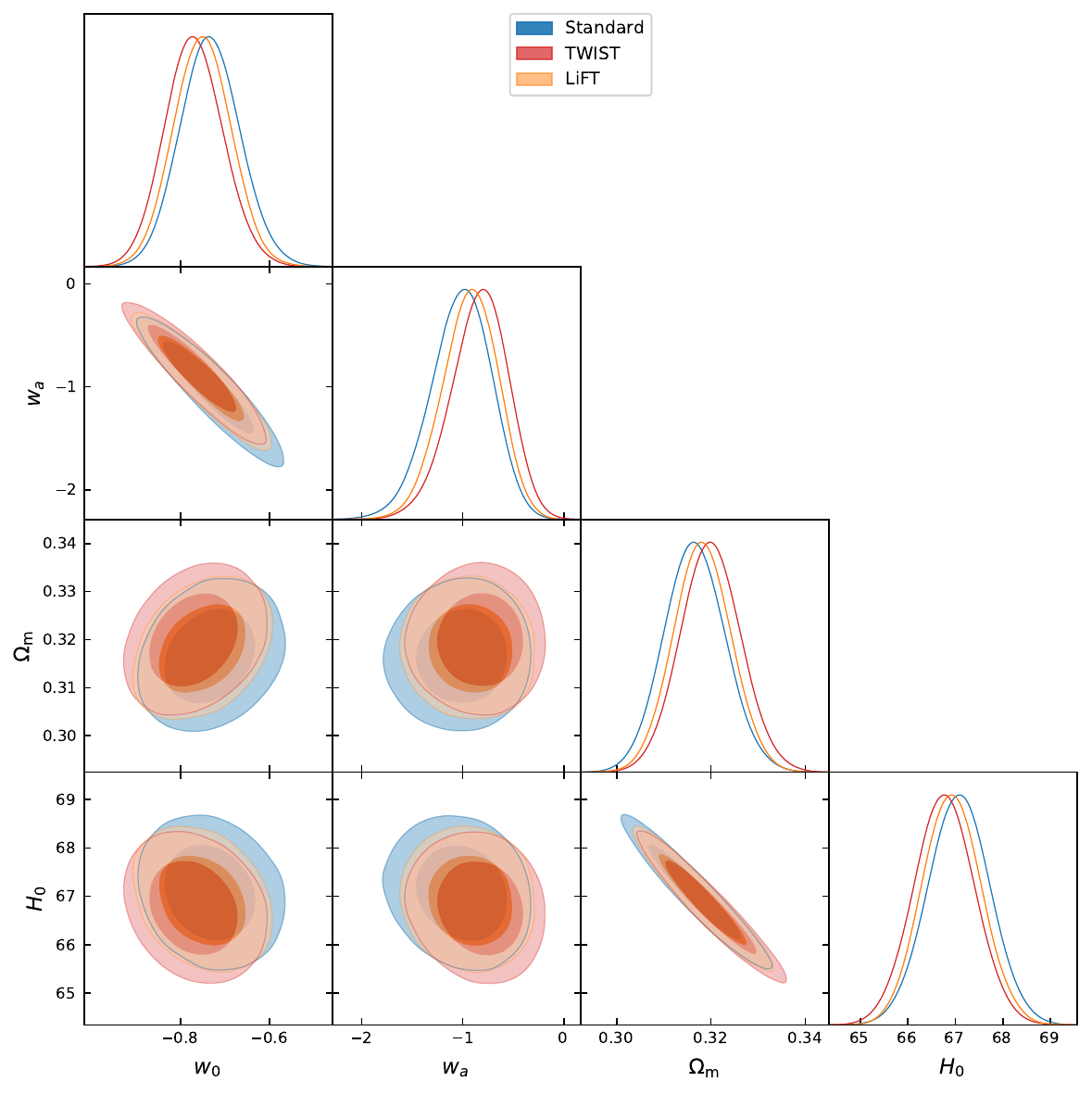}
    \caption{68\% and 95\% confidence-level constraints on $w_0$, $w_a$, $\Omega_{\mathrm{m}}$, and $H_0$ in units of $\mathrm{km\,s^{-1}\,Mpc^{-1}}$ from DESI DR1 BAO combined with CMB and DES Y5 supernova data.
    Blue, red, and orange replace the LRG measurements at $0.4<z<0.6$ and $0.6<z<0.8$ with those from our standard reconstruction, TWIST, and LiFT, respectively.}
    \label{fig:Cosmology}
\end{figure}

Figure~\ref{fig:Cosmology} shows the resulting constraints on $w_0$, $w_a$, $\Omega_{\mathrm{m}}$, and $H_0$ for the DES Y5 combination.
We quantify the preference for dynamical dark energy with $\Delta\chi^2_{\mathrm{MAP}}$, the difference in $\chi^2$ between the maximum a posteriori points of the $\Lambda$CDM and $w_0w_a$CDM models following \citet[][]{DESI:2024mwx}.
We then convert it to the preference for dynamical dark energy over $\Lambda$CDM.
With DES Y5, the preference decreases from $3.8\sigma$ with our standard reconstruction to $3.3\sigma$ with TWIST, and to $3.7\sigma$ with LiFT.
Our standard reconstruction gives nearly the same constraints as the official DESI DR1 BAO measurements, for which \citet[][]{DESI:2024mwx} reported $3.9\sigma$.
Notably, TWIST and LiFT shift the central values in the same direction, which is consistent with the shifts of the LRG dilation parameters in Section~\ref{sec:dr1}.
TWIST reduces the uncertainties on $w_0$ and $w_a$ by at most 6\%, so the lower preference for dynamical dark energy comes mainly from these shifts.
Table~\ref{tab:cosmo_de} lists the results for all three supernova samples.
With TWIST, the preference for dynamical dark energy decreases from $2.5\sigma$ to $2.0\sigma$ with Pantheon+ and from $3.4\sigma$ to $2.9\sigma$ with Union3.
The shift toward $\Lambda$CDM therefore holds for all three supernova compilations.

\begin{table}[t]
\centering
\caption{\label{tab:cosmo_de}
Constraints on $w_0$ and $w_a$ from DESI DR1 BAO combined with CMB and each of
three supernova compilations. The last row of each block gives the preference
for dynamical dark energy over $\Lambda$CDM. In the three columns we replace the
LRG measurements at $0.4<z<0.6$ and $0.6<z<0.8$ with those from our standard reconstruction, TWIST, and LiFT,
and keep all other BAO measurements unchanged.}
\begin{ruledtabular}
\begin{tabular}{lccc}
& Standard & TWIST & LiFT\\
\hline
\multicolumn{4}{l}{DES Y5}\\
$w_0$       & $-0.733 \pm 0.067$ & $-0.769 \pm 0.066$ & $-0.751 \pm 0.064$\\
$w_a$       & $-1.02 \pm 0.30$   & $-0.84 \pm 0.28$   & $-0.93 \pm 0.28$\\
Preference  & $3.8\sigma$        & $3.3\sigma$        & $3.7\sigma$\\
\hline
\multicolumn{4}{l}{Pantheon+}\\
$w_0$       & $-0.832 \pm 0.062$ & $-0.863 \pm 0.061$ & $-0.845 \pm 0.060$\\
$w_a$       & $-0.72 \pm 0.27$   & $-0.56 \pm 0.25$   & $-0.65 \pm 0.25$\\
Preference  & $2.5\sigma$        & $2.0\sigma$        & $2.4\sigma$\\
\hline
\multicolumn{4}{l}{Union3}\\
$w_0$       & $-0.657 \pm 0.100$ & $-0.702 \pm 0.097$ & $-0.679 \pm 0.098$\\
$w_a$       & $-1.23 \pm 0.37$   & $-1.01 \pm 0.35$   & $-1.12 \pm 0.35$\\
Preference  & $3.4\sigma$        & $2.9\sigma$        & $3.3\sigma$\\
\end{tabular}
\end{ruledtabular}
\end{table}

\subsection{Neutrino mass constraints}
\begin{figure}
    \centering
    \includegraphics[width=0.8\linewidth]{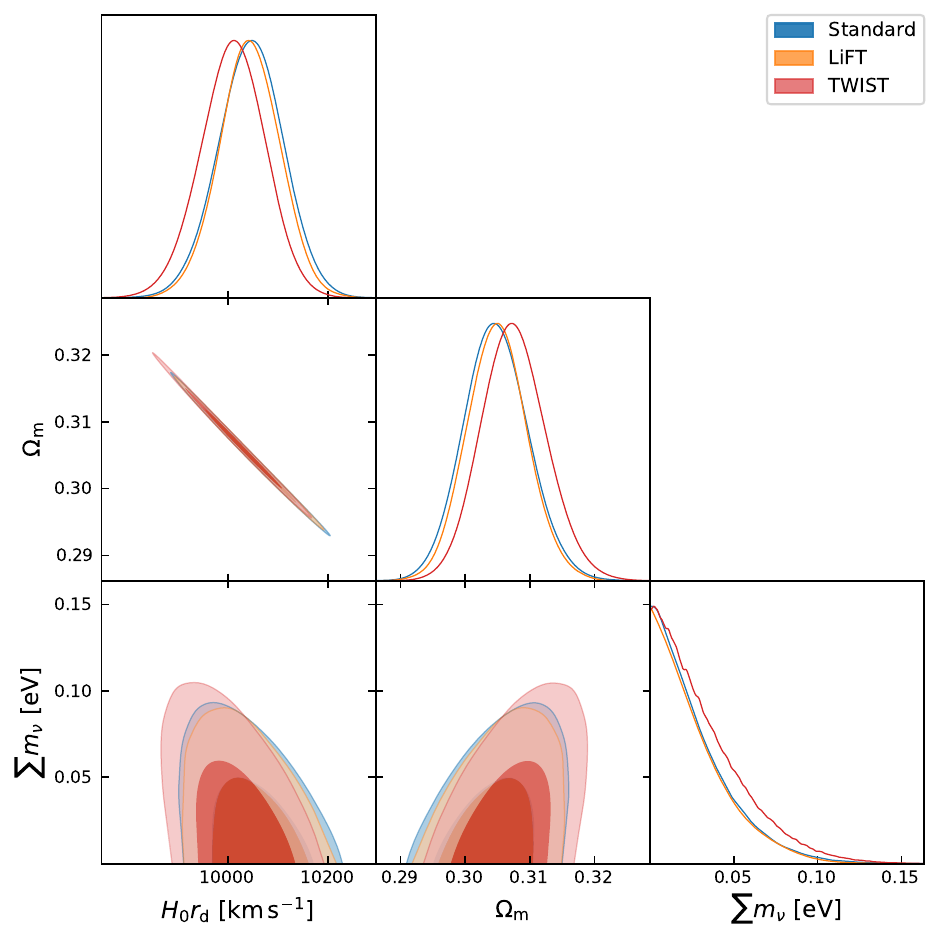}
    \caption{68\% and 95\% confidence-level constraints on $H_0 r_{\mathrm{d}}$, $\Omega_{\mathrm{m}}$, and $\sum m_\nu$ in the $\Lambda$CDM$+\sum m_\nu$ model from DESI DR1 BAO combined with CMB data.
    Blue, red, and orange replace the LRG measurements at $0.4<z<0.6$ and $0.6<z<0.8$ with those from our standard reconstruction, TWIST, and LiFT, respectively.}
    \label{fig:tri_H0rd}
\end{figure}

We next allow the sum of neutrino masses, $\sum m_\nu$, to vary in the $\Lambda$CDM$+\sum m_\nu$ model.
Following \citet[][]{DESI:2024mwx}, we assume three degenerate mass eigenstates with a uniform prior $\sum m_\nu > 0$ and combine the BAO measurements with the same CMB data as in Section~\ref{sec:cosmo}, without supernovae.
As before, the LRG1 and LRG2 measurements are replaced by those from TWIST or LiFT.
With our own standard reconstruction in LRG1 and LRG2, the bound is $\sum m_\nu < 0.0727\,\mathrm{eV}$ at 95\% confidence, nearly identical to the $0.0714\,\mathrm{eV}$ from the official DESI DR1 BAO measurements.
With TWIST, the bound relaxes by 14\% to $\sum m_\nu < 0.0831\,\mathrm{eV}$, whereas LiFT gives $\sum m_\nu < 0.0706\,\mathrm{eV}$, nearly identical to the result from standard reconstruction.
Table~\ref{tab:cosmo_mnu} and Figure~\ref{fig:tri_H0rd} summarize these constraints.

\begin{figure}
    \centering
    \includegraphics[width=0.5\linewidth]{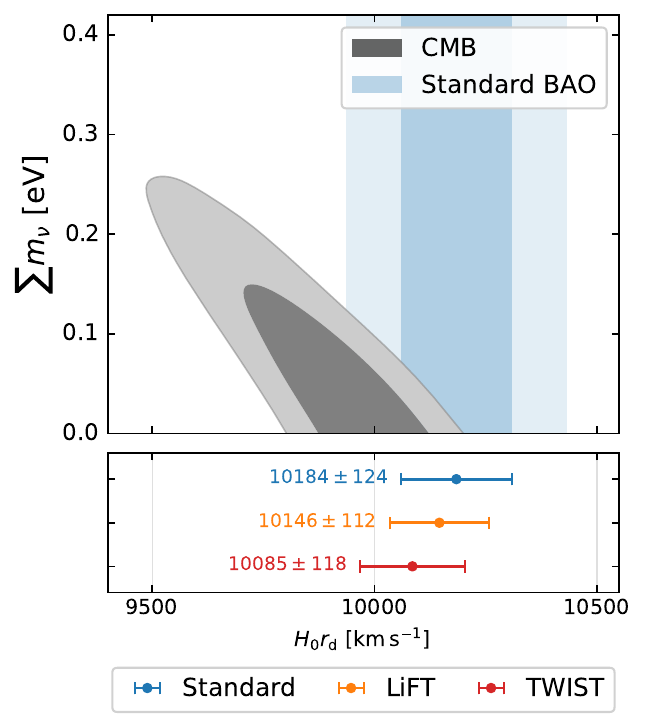}
    \caption{Constraints on $\sum m_\nu$ and $H_0 r_{\mathrm{d}}$ from CMB and BAO data separately.
    In the upper panel, the gray contours show the 68\% and 95\% confidence regions from CMB data alone, and the blue bands show the 68\% and 95\% intervals on $H_0 r_{\mathrm{d}}$ from DESI DR1 BAO with our standard reconstruction in LRG1 and LRG2.
    The lower panel compares the 68\% intervals on $H_0 r_{\mathrm{d}}$ from DESI DR1 BAO alone, with the two lowest-redshift LRG measurements from our standard reconstruction, TWIST, and LiFT.}
    \label{fig:mnu_H0rd}
\end{figure}

The looser bound from TWIST does not reflect a loss of BAO precision.
BAO measurements probe only the background geometry through $\Omega_{\mathrm{m}}$ and $H_0 r_{\mathrm{d}}$, and therefore cannot constrain $\sum m_\nu$ on their own.
In the CMB, the effect of $\sum m_\nu$ on the angular diameter distance to last scattering can be compensated by a lower $H_0$.
CMB data alone therefore allow a degeneracy along which $\sum m_\nu$ increases as $H_0 r_{\mathrm{d}}$ decreases.
BAO data break this degeneracy by measuring $H_0 r_{\mathrm{d}}$ and thereby tighten the upper limit on $\sum m_\nu$ \citep[][]{DESI:2024mwx, 2025PhRvD.112h3515A}.
The resulting bound depends on where the BAO measurement falls along the degeneracy, not only on its precision, as illustrated in Figure~\ref{fig:mnu_H0rd}.
Relative to our standard reconstruction, TWIST reduces the BAO-only uncertainty on $H_0 r_{\mathrm{d}}$ by 5\% but lowers its central value by $0.79\sigma$, where $\sigma$ is the uncertainty from standard reconstruction.
LiFT achieves a larger improvement of 10\% with a smaller downward shift of $0.31\sigma$.
Both shifts point along the degeneracy toward larger $\sum m_\nu$.
For TWIST the shift outweighs the gain in precision, while for LiFT the two effects nearly cancel.
This behavior was anticipated by \citet[][]{DESI:2024mwx}, who noted that future data pulling toward lower $H_0$ would relax the neutrino mass limit even at higher precision, and found a looser bound for the same reason when combining DESI with SDSS BAO.

\begin{table}[t]
\centering
\caption{\label{tab:cosmo_mnu}
Constraints in the $\Lambda$CDM$+\sum m_\nu$ model from DESI DR1 BAO combined
with CMB data. The limit on $\sum m_\nu$ is at 95\% confidence and
$H_0 r_{\mathrm{d}}$ is in $\mathrm{km\,s^{-1}}$. The LRG measurements at
$0.4<z<0.6$ and $0.6<z<0.8$ are replaced by those from our standard reconstruction, TWIST, or LiFT.
All other
BAO measurements are unchanged.
The last row gives $H_0 r_{\mathrm{d}}$ from DESI DR1 BAO alone.}
\begin{ruledtabular}
\begin{tabular}{lccc}
& Standard & TWIST & LiFT\\
\hline
$\sum m_\nu$ [eV]
& $<0.0727$ & $<0.0831$ & $<0.0706$\\

$H_0 r_{\mathrm{d}}$
& $10045 \pm 65$ & $10010 \pm 65$ & $10043 \pm 61$\\

$\Omega_{\mathrm{m}}$
& $0.3048 \pm 0.0050$ & $0.3076 \pm 0.0050$ & $0.3050 \pm 0.0047$\\
\hline
$H_0 r_{\mathrm{d}}$ (BAO only)
& $10184 \pm 124$ & $10085 \pm 118$ & $10146 \pm 112$\\
\end{tabular}
\end{ruledtabular}
\end{table}

\section{Discussion}
\label{sec:discussion}
In this work, we used MadEvolve to discover an explicit BAO reconstruction algorithm, TWIST, and applied it to the DESI DR1 LRG sample. 
The search was performed on mocks incorporating realistic survey geometry, redshift-space distortions, and selection effects, extending earlier applications of MadEvolve beyond periodic, real-space simulations. 
On independent mocks, TWIST reduces the uncertainty on $\alpha_{\mathrm{iso}}$ by 8--11\% and on $\alpha_{\mathrm{AP}}$ by 10--14\% relative to standard reconstruction.
Since BAO uncertainties scale as the inverse square root of the survey volume, this is equivalent to 18--35\% more volume.
Applied to the data without further parameter tuning, it reduces the uncertainty on $\alpha_{\mathrm{iso}}$ by up to 12\% and on $\alpha_{\mathrm{AP}}$ by up to 15\% across the three LRG redshift bins.
These results demonstrate that LLM-driven algorithm discovery can produce practical reconstruction methods that improve cosmological distance measurements from existing survey data. 

Combined with CMB and supernova data, the TWIST measurements in LRG1 and LRG2 lower the preference for dynamical dark energy from 2.5--3.8$\sigma$ to 2.0--3.3$\sigma$, depending on the supernova sample.
Combined with CMB data alone, they relax the upper limit on $\sum m_\nu$ by 14\% to $0.0831\,\mathrm{eV}$.
To our knowledge, these are the first cosmological parameter constraints from AI-based BAO reconstruction.
TWIST may gain more in future DESI data releases, whose higher completeness will increase the number density of the sample.
Indeed, on cubic simulations with a higher number density, it reduces the uncertainties on the dilation parameters by 24--25\%, about twice its improvement on the DR1 cutsky mocks and equivalent to 73--78\% more volume.
For comparison, reconstruction using a CNN-based neural network reaches 28\% on the same simulations \citep[][]{Bayer:2026zcr}.
In addition, having developed an end-to-end pipeline to analyze DESI data, we will be able to search for additional algorithmic improvements with newer LLMs when they appear, and to quickly update the algorithm for future data releases of DESI.

An important feature of TWIST is that the improvement is achieved through a compact and physically interpretable modification based on standard reconstruction. 
Most of the gain arises from a small number of changes to the filtering and density-estimation steps. 
TWIST therefore retains the basic structure of standard reconstruction while modifying only a limited set of well-defined operations. 
This explicit form makes the origin of the improvement easier to inspect and interpret, and provides a useful contrast to more flexible black-box, neural-network-based approaches.
The ideas underlying these modifications have precedents in the literature, and one contribution of the evolutionary search was to identify an effective combination of these ideas and jointly tune the resulting algorithm under realistic survey conditions.

This work also shows that an LLM-discovered algorithm can achieve improvements on real observational data.
Achieving such improvements is generally challenging, as algorithms optimized on simulations may overfit to specific conditions and fail to generalize to real observations \citep[e.g.][]{Modi:2023llw, bayer2025robust}. 
Despite being optimized on a small set of mocks, TWIST has a limited number of tunable parameters and performs robustly across independent simulations and observational data without further tuning. 
These results demonstrate the potential of LLM-driven algorithm discovery to produce practical and robust methods for cosmological data analysis.

One limitation of this work is that TWIST only shifts the galaxy and random catalogs and applies no nonlinear operations to the reconstructed field.
This choice allows its output to be analyzed with DESI's standard two-point function pipeline, which measures the correlation function directly from the shifted catalogs.
In future work, we will allow such operations, with the aim of recovering BAO information beyond what is accessible by shifting the catalogs alone.
Reconstruction also has uses beyond BAO: reconstructed velocities are used to measure the kinetic Sunyaev--Zel'dovich effect \citep[e.g.][]{ACTPol:2015teu, RiedGuachalla2025LRG}, and the reconstructed field can seed constrained realizations \citep[][]{HoffmanRibak1991, Wang2016ELUCID, McAlpine2025Manticore, McAlpine2026}, including of the DESI volume, where they have been used to predict CMB lensing, galaxy lensing, and kinetic Sunyaev--Zel'dovich signals \citep[][]{Bayer:2026iuq}.
The search could be rerun with a metric designed for these purposes.

More broadly, this work demonstrates the potential of LLM-driven evolutionary search for developing algorithms that can be applied to real cosmological observations. 
Notably, these improvements were achieved without modifying the underlying MadEvolve framework, highlighting its flexibility across different scientific applications. 
As LLM capabilities continue to advance, we expect automated algorithm discovery to become an increasingly useful tool for precision cosmology.

\section*{Acknowledgments}
This research used data obtained with the Dark Energy Spectroscopic Instrument (DESI).
DESI construction and operations is managed by the Lawrence Berkeley National Laboratory.
This material is based upon work supported by the U.S. Department of Energy, Office of Science, Office of High-Energy Physics, under Contract No. DE--AC02--05CH11231, and by the National Energy Research Scientific Computing Center, a DOE Office of Science User Facility under the same contract.
Additional support for DESI was provided by the U.S. National Science Foundation (NSF), Division of Astronomical Sciences under Contract No. AST-0950945 to the NSF's National Optical-Infrared Astronomy Research Laboratory; the Science and Technology Facilities Council of the United Kingdom; the Gordon and Betty Moore Foundation; the Heising-Simons Foundation; the French Alternative Energies and Atomic Energy Commission (CEA); the National Council of Humanities, Science and Technology of Mexico (CONAHCYT); the Ministry of Science and Innovation of Spain (MICINN), and by the DESI Member Institutions: \url{www.desi.lbl.gov/collaborating-institutions}.
The DESI collaboration is honored to be permitted to conduct scientific research on I'oligam Du'ag (Kitt Peak), a mountain with particular significance to the Tohono O'odham Nation.
Any opinions, findings, and conclusions or recommendations expressed in this material are those of the author(s) and do not necessarily reflect the views of the U.S. National Science Foundation, the U.S. Department of Energy, or any of the listed funding agencies.

AEB is supported by the National Science Foundation under Cooperative Agreement PHY-2019786 (The NSF AI Institute for Artificial Intelligence and Fundamental Interactions).
M.M.  acknowledges support by the U.S. Department of Energy, Office of Science, Office of High Energy Physics under Award Number DE-SC0017647, by the National Science Foundation (NSF) under Grant Number 2509873, by the Wisconsin Alumni Research Foundation (WARF), and by the Data Science Institute (DSI) at the University of Wisconsin–Madison.  
Part of this work came about from discussion at Aspen Center for Physics, which is supported by National Science Foundation grant PHY-2210452.

We also thank Claude (Anthropic) for assistance with code development and with editing the manuscript.

\appendix

\section{Coverage test}
\label{app:coverage}
\begin{figure}
    \centering
    \includegraphics[width=0.75\linewidth]{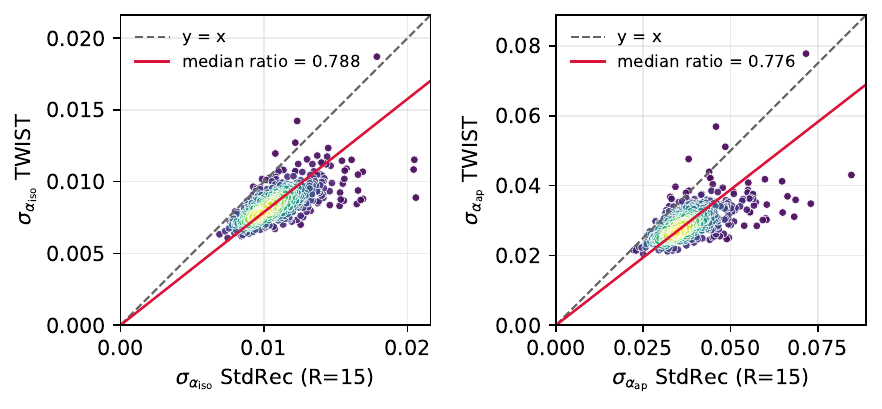}
    \caption{Uncertainties on $\alpha_{\mathrm{iso}}$ and $\alpha_{\mathrm{AP}}$ from TWIST against those from standard reconstruction, for individual fits to the 500 cubic simulations.
    The red line shows the median ratio, and colors indicate the local density of points.}
    \label{fig:Scatter_ReconB}
\end{figure}

\begin{figure}
    \centering
    \includegraphics[width=0.7\linewidth]{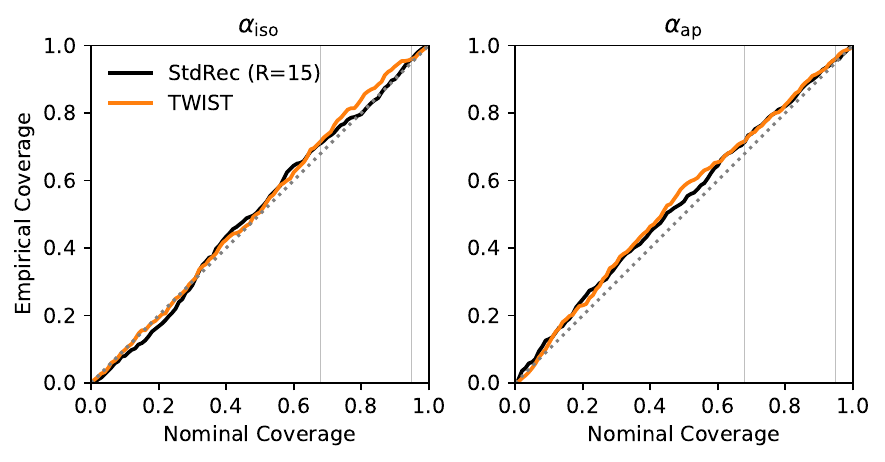}
    \caption{Empirical versus nominal coverage of $\alpha_{\mathrm{iso}}$ and $\alpha_{\mathrm{AP}}$ from individual fits to the 500 cubic simulations, after standard reconstruction and after TWIST.
    The dotted line marks perfect calibration.}
    \label{fig:Coverage_ReconB}
\end{figure}

\begin{figure}
    \centering
    \includegraphics[width=0.7\linewidth]{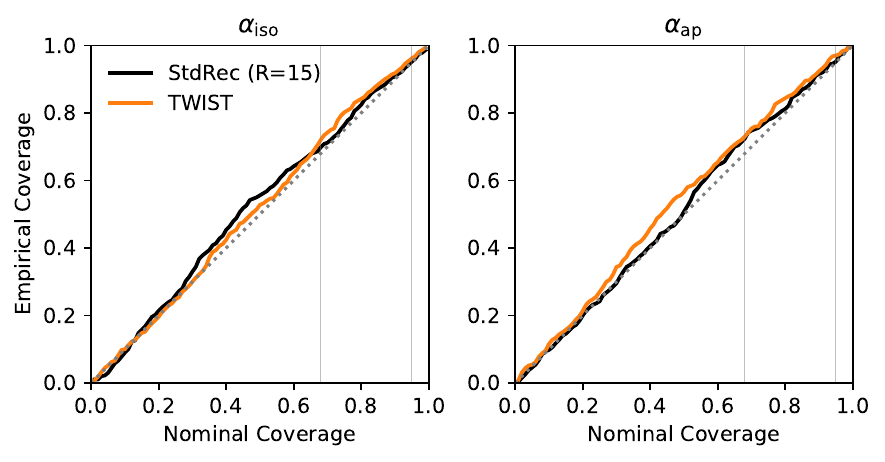}
    \caption{Same as Figure~\ref{fig:Coverage_ReconB}, but with AP distortion.}
    \label{fig:Coverage_ReconB_AP}
\end{figure}

\begin{figure}
    \centering
    \includegraphics[width=0.7\linewidth]{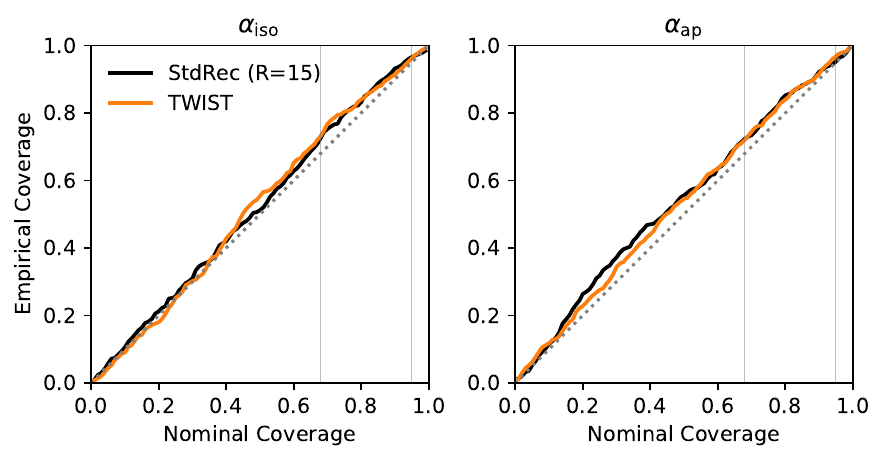}
    \caption{Same as Figure~\ref{fig:Coverage_ReconB}, but with misspecified $\Omega_{\mathrm{m}}$.}
    \label{fig:Coverage_ReconB_Om29}
\end{figure}

To check that the uncertainties from the BAO fits are statistically calibrated, we fit each of the 500 cubic simulations individually, with the same BAO model and covariance as in Figure~\ref{fig:Contour_ReconB}.
For each realization we maximize the posterior and take the best-fit values and uncertainties of $\alpha_{\mathrm{iso}}$ and $\alpha_{\mathrm{AP}}$.
The empirical coverage at a given nominal level is the fraction of realizations whose Gaussian interval at that level contains the true value, which is $\alpha_{\mathrm{iso}}=\alpha_{\mathrm{AP}}=1$ in the fiducial case.
Figure~\ref{fig:Coverage_ReconB} shows that both reconstructions are well calibrated, with empirical coverage of 71--72\% at the nominal 68\% level and 96\% at the nominal 95\% level.
The same holds with the AP distortion and with the misspecified $\Omega_{\mathrm{m}}$, using the true values given in Section~\ref{sec:cubic}. The empirical coverage is then 70--73\% at the nominal 68\% level and 95--97\% at the nominal 95\% level, as shown in Figures~\ref{fig:Coverage_ReconB_AP} and~\ref{fig:Coverage_ReconB_Om29}.
Figure~\ref{fig:Scatter_ReconB} compares the uncertainties realization by realization. The median ratio of the TWIST uncertainty to that of standard reconstruction is 0.79 for $\alpha_{\mathrm{iso}}$ and 0.78 for $\alpha_{\mathrm{AP}}$.

\section{Individual fittings of cutsky mocks}
\label{app:mock_scatter}
\begin{figure}
    \centering
    \includegraphics[width=0.9\linewidth]{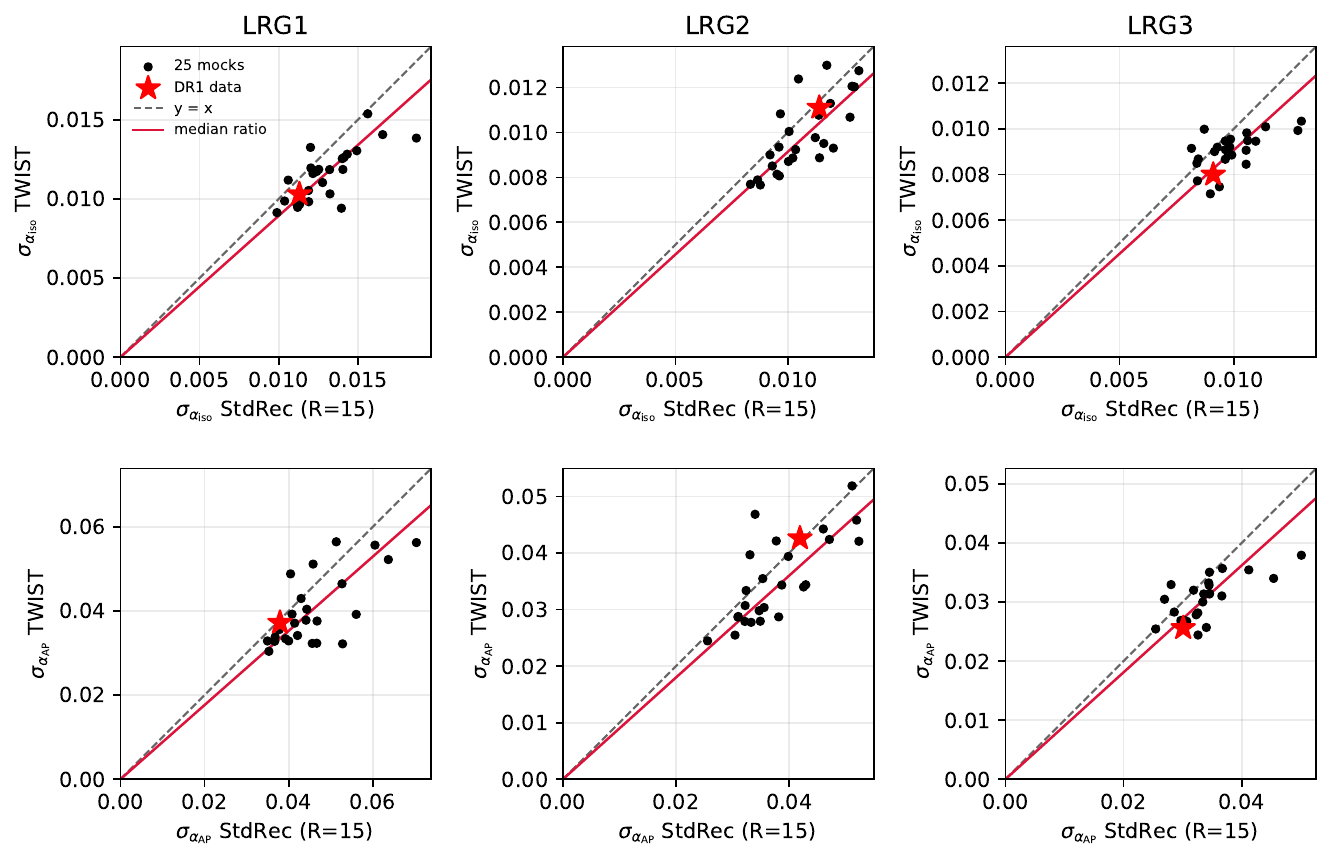}
    \caption{Uncertainties on $\alpha_{\mathrm{iso}}$ (top) and $\alpha_{\mathrm{AP}}$ (bottom) from TWIST against those from standard reconstruction, for individual fits to the 25 cutsky mocks (black points) and to the DESI DR1 data (red stars) in the three LRG bins.
    The dashed line marks equal uncertainties, and the red line shows the median ratio of the mocks.}
    \label{fig:Scatter_LRG_mocks}
\end{figure}

To quantify how the improvement from TWIST varies among realizations, we fit each of the 25 cutsky mocks individually in the three LRG bins, with the same BAO model and priors as in Section~\ref{sec:baofitting}.
Figure~\ref{fig:Scatter_LRG_mocks} compares the uncertainties from TWIST with those from standard reconstruction.
The mean reduction in LRG1, LRG2, and LRG3 is 11\%, 8\%, and 8\% for $\alpha_{\mathrm{iso}}$, with a standard deviation of 9, 10, and 10 percentage points, and 12\%, 7\%, and 9\% for $\alpha_{\mathrm{AP}}$, with a standard deviation of 14, 14, and 11 percentage points. The scatter is comparable to the mean improvement, so in some individual realizations standard reconstruction gives the tighter constraint.
The DR1 measurements, shown as stars in Figure~\ref{fig:Scatter_LRG_mocks}, fall well within this distribution.
The same fits show that the ratio of the scatter of the best-fit values to the quoted uncertainty is similar for the two methods in every bin, so the uncertainties from TWIST are as reliable as those from standard reconstruction.

\section{Prior}
\label{app:prior}

The priors on the damping scales $\Sigma_s, \Sigma_\parallel, \Sigma_\perp$ should be centered close to their true values to keep the BAO fits unbiased, and be wide enough to avoid overconfident constraints.
We apply the Gaussian priors of the DESI DR1 analysis \citep[][]{DESI:2024uvr, DESI:2024cru}: $\Sigma_\parallel \sim \mathcal{N}(6, 2)$, $\Sigma_\perp \sim \mathcal{N}(3, 1)$, and $\Sigma_s \sim \mathcal{N}(2, 2)$ in $h^{-1}\mathrm{Mpc}$ to both standard reconstruction and TWIST in our work.
These priors were originally designed for standard reconstruction.
To check whether these priors also apply to TWIST, we fit the correlation function multipoles averaged over the 25 cutsky mocks, for both standard reconstruction and TWIST in all three LRG bins.
In these fits we replace the priors on $\Sigma_\parallel$ and $\Sigma_\perp$ with uniform priors in $[0, 20]\,h^{-1}\mathrm{Mpc}$, and keep the Gaussian prior on $\Sigma_s$. 
All other settings are the same as in Section~\ref{sec:baofitting}.

Table~\ref{tab:prior} lists the best-fit damping scales of these fittings.
For both reconstructions, the best-fit $\Sigma_\parallel$ and $\Sigma_\perp$ differ from the DESI prior centers by at most $1.3\,h^{-1}\mathrm{Mpc}$.
\citet[][]{Chen:2024tfp} showed that even with the damping scales fixed, offsets below about $2\,h^{-1}\mathrm{Mpc}$ bias $\alpha_{\mathrm{iso}}$ and $\alpha_{\mathrm{AP}}$ by less than 0.1\% and 0.2\%, respectively.
We therefore use the DESI DR1 priors for both standard reconstruction and TWIST.
Note that we do not calibrate the prior on $\Sigma_s$, since \citet[][]{Chen:2024tfp} found no notable impact of $\Sigma_s$ on the BAO parameters, as the model applies it only to the smooth component.

\begin{table*}[t]
\centering
\caption{\label{tab:prior}
Best-fit damping scales in $h^{-1}\mathrm{Mpc}$ from fits to the correlation function multipoles averaged over 25 cutsky mocks, with uniform priors on $\Sigma_\parallel$ and $\Sigma_\perp$.
The DESI DR1 prior centers are $\Sigma_\parallel = 6$, $\Sigma_\perp = 3$, and $\Sigma_s = 2\,h^{-1}\mathrm{Mpc}$.}
\begin{ruledtabular}
\begin{tabular}{lcccccc}
& \multicolumn{2}{c}{LRG1}  & \multicolumn{2}{c}{LRG2} & \multicolumn{2}{c}{LRG3}\\
& Standard & TWIST  & Standard & TWIST  & Standard & TWIST\\
\hline
$\Sigma_\parallel$
& 7.2 & 6.5
& 5.9 & 5.8
& 6.9 & 6.0\\

$\Sigma_\perp$
& 2.7 & 3.0
& 3.4 & 3.5
& 2.1 & 1.7\\

$\Sigma_s$
& 1.1 & 1.2
& 1.4 & 1.4
& 1.3 & 1.4\\
\end{tabular}
\end{ruledtabular}
\end{table*}

\section{Optimizing implicit field-level inference with an LLM agent} \label{app:cnn} 
We also examined whether an implicit field-level inference method \citep[][]{Bayer:2026zcr}, the subgrid CNN of \citet[][]{Parker:2025mtg}, can be improved with an LLM. 
We trained the CNN on the cubic simulations described in Section~\ref{sec:dataset}, with the redshift-space galaxy overdensity and the standard reconstruction as input and the linear density field as the target. 
Instead of the evolutionary search, we used an LLM coding agent to propose modifications and evaluated each of them under a fixed training protocol on held-out simulations. 
The modifications covered the network architecture, the $k$-weighting of the loss, the input channels, and a graph-neural-network front end acting directly on the galaxy positions. 
When both networks are trained for 100 epochs on 90 simulations, the best modified architecture improves $\mathcal{O}^{\mathrm{Fisher}}$ (Section~\ref{sec:eva_met}) over the original one by only 0.3\% on nine held-out simulations, and the other modifications gave even smaller gains. 
Given these diminishing returns, we did not include the CNN in the evolutionary search.

\begin{table}[]
\centering
\caption{\label{tab:twist_params}
Parameters of TWIST, used for the cutsky mocks, the cubic simulations, and the DESI DR1 data.}
\setlength{\tabcolsep}{10pt}
\begin{tabular}{lcc}
\hline\hline
Parameter & Pass 1 & Pass 2 \\
\hline
$\Sigma_{\rm sm}$ [$h^{-1}\mathrm{Mpc}$] & 1.60 & 1.60 \\
$k_w$ [$h\,\mathrm{Mpc}^{-1}$] & 0.606 & 1.50 \\
$A$ & 0.911 & 1.01 \\
$c_{\rm t}$ & 0.621 & 0.490 \\
\hline
$p$ & \multicolumn{2}{c}{2.75} \\
$\Sigma_{\rm t}$ [$h^{-1}\mathrm{Mpc}$] & \multicolumn{2}{c}{4.18} \\
$\Sigma_{\rm sel}$ [$h^{-1}\mathrm{Mpc}$] & \multicolumn{2}{c}{12.6} \\
$\epsilon$ & \multicolumn{2}{c}{0.151} \\
$w$ & \multicolumn{2}{c}{0.500} \\
\hline\hline
\end{tabular}
\end{table}

\section{TWIST parameters}
\label{app:twist_params}
Table~\ref{tab:twist_params} lists the values of the TWIST parameters defined in Section~\ref{sec:twist}.
We use the same values for the cutsky mocks, the cubic simulations, and the DESI DR1 data.
Note that $\Sigma_{\rm sm}=1.6\,h^{-1}\mathrm{Mpc}$ is smaller than the $15\,h^{-1}\mathrm{Mpc}$ of standard reconstruction, and smaller than the ${\sim}7\,h^{-1}\mathrm{Mpc}$ mesh cells, so TWIST leaves the galaxy density essentially unsmoothed.
In standard reconstruction, the heavy smoothing also keeps the overdensity estimate stable where galaxies are sparse.
TWIST instead divides by a selection function that is smoothed separately on $\Sigma_{\rm sel}=12.6\,h^{-1}\mathrm{Mpc}$ and bounded below by the floor $\epsilon$, which keeps the estimate stable while retaining more small-scale modes.

\bibliography{sample631}

@article{Feng:2016yhg,
    author = "Feng, Yu and Chu, Man-Yat and Seljak, Uros and McDonald, Patrick",
    title = "{FastPM: a new scheme for fast simulations of dark matter and haloes}",
    eprint = "1603.00476",
    archivePrefix = "arXiv",
    primaryClass = "astro-ph.CO",
    doi = "10.1093/mnras/stw2123",
    journal = "Mon. Not. Roy. Astron. Soc.",
    volume = "463",
    number = "3",
    pages = "2273",
    year = "2016"
}

@article{Bayer:2021xnv,
    author = "Bayer, Adrian E. and Banerjee, Arka and Feng, Yu",
    title = "{A fast particle-mesh simulation of non-linear cosmological structure formation with massive neutrinos}",
    eprint = "2007.13394",
    archivePrefix = "arXiv",
    primaryClass = "astro-ph.CO",
    doi = "10.1088/1475-7516/2021/01/016",
    journal = "JCAP",
    volume = "01",
    pages = "016",
    year = "2021"
}

@article{Zheng:2005pw,
    author = "Zheng, Zheng and Berlind, Andreas A. and Weinberg, David H. and others",
    title = "{Theoretical Models of the Halo Occupation Distribution: Separating Central and Satellite Galaxies}",
    eprint = "astro-ph/0408564",
    archivePrefix = "arXiv",
    doi = "10.1086/466510",
    journal = "Astrophys. J.",
    volume = "633",
    pages = "791",
    year = "2005"
}

@article{Ding:2024gwt,
    author = "Ding, Zhejie and others",
    title = "{Suppressing the sample variance of DESI-like galaxy clustering with fast simulations}",
    eprint = "2404.03117",
    archivePrefix = "arXiv",
    primaryClass = "astro-ph.CO",
    doi = "10.1088/1475-7516/2025/01/143",
    journal = "JCAP",
    volume = "01",
    pages = "143",
    year = "2025"
}

@article{Forero-Sanchez:2024bjh,
    author = "Forero-S{\'a}nchez, D. and others",
    title = "{Analytical and EZmock covariance validation for the DESI 2024 results}",
    eprint = "2411.12027",
    archivePrefix = "arXiv",
    primaryClass = "astro-ph.CO",
    reportNumber = "FERMILAB-PUB-24-0851-PPD",
    doi = "10.1088/1475-7516/2025/04/055",
    journal = "JCAP",
    volume = "04",
    pages = "055",
    year = "2025"
}

@article{Feldman:1993ky,
    author = "Feldman, Hume A. and Kaiser, Nick and Peacock, John A.",
    title = "{Power spectrum analysis of three-dimensional redshift surveys}",
    eprint = "astro-ph/9304022",
    archivePrefix = "arXiv",
    reportNumber = "UM-AC-93-5",
    doi = "10.1086/174036",
    journal = "Astrophys. J.",
    volume = "426",
    pages = "23--37",
    year = "1994"
}

@article{DESI:2024uvr,
    author = "Adame, A. G. and others",
    collaboration = "DESI",
    title = "{DESI 2024 III: baryon acoustic oscillations from galaxies and quasars}",
    eprint = "2404.03000",
    archivePrefix = "arXiv",
    primaryClass = "astro-ph.CO",
    reportNumber = "FERMILAB-PUB-24-0159-PPD",
    doi = "10.1088/1475-7516/2025/04/012",
    journal = "JCAP",
    volume = "04",
    pages = "012",
    year = "2025"
}

@article{Maksimova:2021ynf,
    author = "Maksimova, Nina A. and Garrison, Lehman H. and Eisenstein, Daniel J. and Hadzhiyska, Boryana and Bose, Sownak and Satterthwaite, Thomas P.",
    title = "{AbacusSummit: a massive set of high-accuracy, high-resolution N-body simulations}",
    eprint = "2110.11398",
    archivePrefix = "arXiv",
    primaryClass = "astro-ph.CO",
    doi = "10.1093/mnras/stab2484",
    journal = "Mon. Not. Roy. Astron. Soc.",
    volume = "508",
    number = "3",
    pages = "4017--4037",
    year = "2021"
}

@article{Burden:2015pfa,
    author = "Burden, Angela and Percival, Will J. and Howlett, Cullan",
    title = "{Reconstruction in Fourier space}",
    eprint = "1504.02591",
    archivePrefix = "arXiv",
    primaryClass = "astro-ph.CO",
    doi = "10.1093/mnras/stv1581",
    journal = "Mon. Not. Roy. Astron. Soc.",
    volume = "453",
    number = "1",
    pages = "456--468",
    year = "2015"
}

@article{Parker:2025mtg,
    author = "Parker, Liam and Bayer, Adrian E. and Seljak, Uros",
    title = "{Initial conditions from galaxies: machine-learning subgrid correction to standard reconstruction}",
    eprint = "2504.01092",
    archivePrefix = "arXiv",
    primaryClass = "astro-ph.CO",
    doi = "10.1088/1475-7516/2025/09/039",
    journal = "JCAP",
    volume = "09",
    pages = "039",
    year = "2025"
}

@article{Eisenstein:2006nk,
    author = "Eisenstein, Daniel J. and Seo, Hee-jong and Sirko, Edwin and Spergel, David",
    title = "{Improving Cosmological Distance Measurements by Reconstruction of the Baryon Acoustic Peak}",
    eprint = "astro-ph/0604362",
    archivePrefix = "arXiv",
    doi = "10.1086/518712",
    journal = "Astrophys. J.",
    volume = "664",
    pages = "675--679",
    year = "2007"
}

@inproceedings{Bayer:2023rmj,
    author = "Bayer, Adrian E. and Seljak, Uros and Modi, Chirag",
    title = "{Field-Level Inference with Microcanonical Langevin Monte Carlo}",
    booktitle = "{40th International Conference on Machine Learning}",
    eprint = "2307.09504",
    archivePrefix = "arXiv",
    primaryClass = "astro-ph.CO",
    month = "7",
    year = "2023"
}

@article{Bayer:2026zcr,
    author = "Bayer, Adrian E. and Parker, Liam and Valcin, David and Chen, Shi-Fan and Modi, Chirag and Seljak, Uros",
    title = "{Field-Level Inference from Galaxies: BAO Reconstruction}",
    eprint = "2603.15732",
    archivePrefix = "arXiv",
    primaryClass = "astro-ph.CO",
    doi = "10.3847/1538-4357/aea4a7",
    journal = "Astrophys. J.",
    volume = "1012",
    number = "2",
    pages = "198",
    year = "2026"
}

@article{Mao:2020vdp,
    author = "Mao, Tian-Xiang and Wang, Jie and Li, Baojiu and Cai, Yan-Chuan and Falck, Bridget and Neyrinck, Mark and Szalay, Alex",
    title = "{Baryon acoustic oscillations reconstruction using convolutional neural networks}",
    eprint = "2002.10218",
    archivePrefix = "arXiv",
    primaryClass = "astro-ph.CO",
    doi = "10.1093/mnras/staa3741",
    journal = "Mon. Not. Roy. Astron. Soc.",
    volume = "501",
    number = "1",
    pages = "1499--1510",
    year = "2021"
}

@article{Shallue:2022mhf,
    author = "Shallue, Christopher J. and Eisenstein, Daniel J.",
    title = "{Reconstructing cosmological initial conditions from late-time structure with convolutional neural networks}",
    eprint = "2207.12511",
    archivePrefix = "arXiv",
    primaryClass = "astro-ph.CO",
    doi = "10.1093/mnras/stad528",
    journal = "Mon. Not. Roy. Astron. Soc.",
    volume = "520",
    number = "4",
    pages = "6256--6267",
    year = "2023"
}

@article{Chen:2023uup,
    author = "Chen, Xinyi and Zhu, Fangzhou and Gaines, Sasha and Padmanabhan, Nikhil",
    title = "{Effective cosmic density field reconstruction with convolutional neural network}",
    eprint = "2306.10538",
    archivePrefix = "arXiv",
    primaryClass = "astro-ph.CO",
    doi = "10.1093/mnras/stad1868",
    journal = "Mon. Not. Roy. Astron. Soc.",
    volume = "523",
    number = "4",
    pages = "6272--6281",
    year = "2023"
}

@article{Schmittfull:2017uhh,
    author = "Schmittfull, Marcel and Baldauf, Tobias and Zaldarriaga, Matias",
    title = "{Iterative initial condition reconstruction}",
    eprint = "1704.06634",
    archivePrefix = "arXiv",
    primaryClass = "astro-ph.CO",
    doi = "10.1103/PhysRevD.96.023505",
    journal = "Phys. Rev. D",
    volume = "96",
    number = "2",
    pages = "023505",
    year = "2017"
}

@article{Zhu:2016sjc,
    author = "Zhu, Hong-Ming and Yu, Yu and Pen, Ue-Li and Chen, Xuelei and Yu, Hao-Ran",
    title = "{Nonlinear reconstruction}",
    eprint = "1611.09638",
    archivePrefix = "arXiv",
    primaryClass = "astro-ph.CO",
    doi = "10.1103/PhysRevD.96.123502",
    journal = "Phys. Rev. D",
    volume = "96",
    number = "12",
    pages = "123502",
    year = "2017"
}

@article{Shi:2017gqs,
    author = "Shi, Yanlong and Cautun, Marius and Li, Baojiu",
    title = "{New method for initial density reconstruction}",
    eprint = "1709.06350",
    archivePrefix = "arXiv",
    primaryClass = "astro-ph.CO",
    doi = "10.1103/PhysRevD.97.023505",
    journal = "Phys. Rev. D",
    volume = "97",
    number = "2",
    pages = "023505",
    year = "2018"
}

@article{SDSS:2005xqv,
    author = "Eisenstein, Daniel J. and others",
    collaboration = "SDSS",
    title = "{Detection of the Baryon Acoustic Peak in the Large-Scale Correlation Function of SDSS Luminous Red Galaxies}",
    eprint = "astro-ph/0501171",
    archivePrefix = "arXiv",
    reportNumber = "FERMILAB-PUB-05-057-A-CD",
    doi = "10.1086/466512",
    journal = "Astrophys. J.",
    volume = "633",
    pages = "560--574",
    year = "2005"
}

@article{2dFGRS:2005yhx,
    author = "Cole, Shaun and others",
    collaboration = "2dFGRS",
    title = "{The 2dF Galaxy Redshift Survey: Power-spectrum analysis of the final dataset and cosmological implications}",
    eprint = "astro-ph/0501174",
    archivePrefix = "arXiv",
    doi = "10.1111/j.1365-2966.2005.09318.x",
    journal = "Mon. Not. Roy. Astron. Soc.",
    volume = "362",
    pages = "505--534",
    year = "2005"
}

@article{Sunyaev:1970eu,
    author = "Sunyaev, R. A. and Zeldovich, Ya. B.",
    title = "{Small scale fluctuations of relic radiation}",
    journal = "Astrophys. Space Sci.",
    volume = "7",
    pages = "3--19",
    year = "1970"
}

@article{Peebles:1970ag,
    author = "Peebles, P. J. E. and Yu, J. T.",
    title = "{Primeval adiabatic perturbation in an expanding universe}",
    doi = "10.1086/150713",
    journal = "Astrophys. J.",
    volume = "162",
    pages = "815--836",
    year = "1970"
}

@article{WMAP:2003elm,
    author = "Spergel, D. N. and others",
    collaboration = "WMAP",
    title = "{First year Wilkinson Microwave Anisotropy Probe (WMAP) observations: Determination of cosmological parameters}",
    eprint = "astro-ph/0302209",
    archivePrefix = "arXiv",
    doi = "10.1086/377226",
    journal = "Astrophys. J. Suppl.",
    volume = "148",
    pages = "175--194",
    year = "2003"
}

@article{Planck:2018vyg,
    author = "Aghanim, N. and others",
    collaboration = "Planck",
    title = "{Planck 2018 results. VI. Cosmological parameters}",
    eprint = "1807.06209",
    archivePrefix = "arXiv",
    primaryClass = "astro-ph.CO",
    doi = "10.1051/0004-6361/201833910",
    journal = "Astron. Astrophys.",
    volume = "641",
    pages = "A6",
    year = "2020",
    note = "[Erratum: Astron.Astrophys. 652, C4 (2021)]"
}

@article{BOSS:2016wmc,
    author = "Alam, Shadab and others",
    collaboration = "BOSS",
    title = "{The clustering of galaxies in the completed SDSS-III Baryon Oscillation Spectroscopic Survey: cosmological analysis of the DR12 galaxy sample}",
    eprint = "1607.03155",
    archivePrefix = "arXiv",
    primaryClass = "astro-ph.CO",
    doi = "10.1093/mnras/stx721",
    journal = "Mon. Not. Roy. Astron. Soc.",
    volume = "470",
    number = "3",
    pages = "2617--2652",
    year = "2017"
}

@article{eBOSS:2020yzd,
    author = "Alam, Shadab and others",
    collaboration = "eBOSS",
    title = "{Completed SDSS-IV extended Baryon Oscillation Spectroscopic Survey: Cosmological implications from two decades of spectroscopic surveys at the Apache Point Observatory}",
    eprint = "2007.08991",
    archivePrefix = "arXiv",
    primaryClass = "astro-ph.CO",
    doi = "10.1103/PhysRevD.103.083533",
    journal = "Phys. Rev. D",
    volume = "103",
    number = "8",
    pages = "083533",
    year = "2021"
}

@ARTICLE{2016arXiv161100036D,
       author = {{DESI Collaboration} and {Aghamousa}, Amir and {Aguilar}, Jessica and {Ahlen}, Steve and {Alam}, Shadab and {Allen}, Lori E. and {Allende Prieto}, Carlos and {Annis}, James and {Bailey}, Stephen and {Balland}, Christophe and {Ballester}, Otger and {Baltay}, Charles and {Beaufore}, Lucas and {Bebek}, Chris and {Beers}, Timothy C. and {Bell}, Eric F. and {Bernal}, Jos{\'e} Luis and {Besuner}, Robert and {Beutler}, Florian and {Blake}, Chris and {Bleuler}, Hannes and {Blomqvist}, Michael and {Blum}, Robert and {Bolton}, Adam S. and {Briceno}, Cesar and {Brooks}, David and {Brownstein}, Joel R. and {Buckley-Geer}, Elizabeth and {Burden}, Angela and {Burtin}, Etienne and {Busca}, Nicolas G. and {Cahn}, Robert N. and {Cai}, Yan-Chuan and {Cardiel-Sas}, Laia and {Carlberg}, Raymond G. and {Carton}, Pierre-Henri and {Casas}, Ricard and {Castander}, Francisco J. and {Cervantes-Cota}, Jorge L. and {Claybaugh}, Todd M. and {Close}, Madeline and {Coker}, Carl T. and {Cole}, Shaun and {Comparat}, Johan and {Cooper}, Andrew P. and {Cousinou}, M.-C. and {Crocce}, Martin and {Cuby}, Jean-Gabriel and {Cunningham}, Daniel P. and {Davis}, Tamara M. and {Dawson}, Kyle S. and {de la Macorra}, Axel and {De Vicente}, Juan and {Delubac}, Timoth{\'e}e and {Derwent}, Mark and {Dey}, Arjun and {Dhungana}, Govinda and {Ding}, Zhejie and {Doel}, Peter and {Duan}, Yutong T. and {Ealet}, Anne and {Edelstein}, Jerry and {Eftekharzadeh}, Sarah and {Eisenstein}, Daniel J. and {Elliott}, Ann and {Escoffier}, St{\'e}phanie and {Evatt}, Matthew and {Fagrelius}, Parker and {Fan}, Xiaohui and {Fanning}, Kevin and {Farahi}, Arya and {Farihi}, Jay and {Favole}, Ginevra and {Feng}, Yu and {Fernandez}, Enrique and {Findlay}, Joseph R. and {Finkbeiner}, Douglas P. and {Fitzpatrick}, Michael J. and {Flaugher}, Brenna and {Flender}, Samuel and {Font-Ribera}, Andreu and {Forero-Romero}, Jaime E. and {Fosalba}, Pablo and {Frenk}, Carlos S. and {Fumagalli}, Michele and {Gaensicke}, Boris T. and {Gallo}, Giuseppe and {Garcia-Bellido}, Juan and {Gaztanaga}, Enrique and {Pietro Gentile Fusillo}, Nicola and {Gerard}, Terry and {Gershkovich}, Irena and {Giannantonio}, Tommaso and {Gillet}, Denis and {Gonzalez-de-Rivera}, Guillermo and {Gonzalez-Perez}, Violeta and {Gott}, Shelby and {Graur}, Or and {Gutierrez}, Gaston and {Guy}, Julien and {Habib}, Salman and {Heetderks}, Henry and {Heetderks}, Ian and {Heitmann}, Katrin and {Hellwing}, Wojciech A. and {Herrera}, David A. and {Ho}, Shirley and {Holland}, Stephen and {Honscheid}, Klaus and {Huff}, Eric and {Hutchinson}, Timothy A. and {Huterer}, Dragan and {Hwang}, Ho Seong and {Illa Laguna}, Joseph Maria and {Ishikawa}, Yuzo and {Jacobs}, Dianna and {Jeffrey}, Niall and {Jelinsky}, Patrick and {Jennings}, Elise and {Jiang}, Linhua and {Jimenez}, Jorge and {Johnson}, Jennifer and {Joyce}, Richard and {Jullo}, Eric and {Juneau}, St{\'e}phanie and {Kama}, Sami and {Karcher}, Armin and {Karkar}, Sonia and {Kehoe}, Robert and {Kennamer}, Noble and {Kent}, Stephen and {Kilbinger}, Martin and {Kim}, Alex G. and {Kirkby}, David and {Kisner}, Theodore and {Kitanidis}, Ellie and {Kneib}, Jean-Paul and {Koposov}, Sergey and {Kovacs}, Eve and {Koyama}, Kazuya and {Kremin}, Anthony and {Kron}, Richard and {Kronig}, Luzius and {Kueter-Young}, Andrea and {Lacey}, Cedric G. and {Lafever}, Robin and {Lahav}, Ofer and {Lambert}, Andrew and {Lampton}, Michael and {Landriau}, Martin and {Lang}, Dustin and {Lauer}, Tod R. and {Le Goff}, Jean-Marc and {Le Guillou}, Laurent and {Le Van Suu}, Auguste and {Lee}, Jae Hyeon and {Lee}, Su-Jeong and {Leitner}, Daniela and {Lesser}, Michael and {Levi}, Michael E. and {L'Huillier}, Benjamin and {Li}, Baojiu and {Liang}, Ming and {Lin}, Huan and {Linder}, Eric and {Loebman}, Sarah R. and {Luki{\'c}}, Zarija and {Ma}, Jun and {MacCrann}, Niall and {Magneville}, Christophe and {Makarem}, Laleh and {Manera}, Marc and {Manser}, Christopher J. and {Marshall}, Robert and {Martini}, Paul and {Massey}, Richard and {Matheson}, Thomas and {McCauley}, Jeremy and {McDonald}, Patrick and {McGreer}, Ian D. and {Meisner}, Aaron and {Metcalfe}, Nigel and {Miller}, Timothy N. and {Miquel}, Ramon and {Moustakas}, John and {Myers}, Adam and {Naik}, Milind and {Newman}, Jeffrey A. and {Nichol}, Robert C. and {Nicola}, Andrina and {Nicolati da Costa}, Luiz and {Nie}, Jundan and {Niz}, Gustavo and {Norberg}, Peder and {Nord}, Brian and {Norman}, Dara and {Nugent}, Peter and {O'Brien}, Thomas and {Oh}, Minji and {Olsen}, Knut A.~G.},
        title = "{The DESI Experiment Part I: Science,Targeting, and Survey Design}",
      journal = {arXiv e-prints},
         year = 2016,
        month = oct,
          eid = {arXiv:1611.00036},
        pages = {arXiv:1611.00036},
          doi = {10.48550/arXiv.1611.00036},
archivePrefix = {arXiv},
       eprint = {1611.00036},
 primaryClass = {astro-ph.IM},
       adsurl = {https://ui.adsabs.harvard.edu/abs/2016arXiv161100036D}
}

@ARTICLE{2009arXiv0912.0201L,
       author = {{LSST Science Collaboration} and {Abell}, Paul A. and {Allison}, Julius and {Anderson}, Scott F. and {Andrew}, John R. and {Angel}, J. Roger P. and {Armus}, Lee and {Arnett}, David and {Asztalos}, S.~J. and {Axelrod}, Tim S. and {Bailey}, Stephen and {Ballantyne}, D.~R. and {Bankert}, Justin R. and {Barkhouse}, Wayne A. and {Barr}, Jeffrey D. and {Barrientos}, L. Felipe and {Barth}, Aaron J. and {Bartlett}, James G. and {Becker}, Andrew C. and {Becla}, Jacek and {Beers}, Timothy C. and {Bernstein}, Joseph P. and {Biswas}, Rahul and {Blanton}, Michael R. and {Bloom}, Joshua S. and {Bochanski}, John J. and {Boeshaar}, Pat and {Borne}, Kirk D. and {Bradac}, Marusa and {Brandt}, W.~N. and {Bridge}, Carrie R. and {Brown}, Michael E. and {Brunner}, Robert J. and {Bullock}, James S. and {Burgasser}, Adam J. and {Burge}, James H. and {Burke}, David L. and {Cargile}, Phillip A. and {Chandrasekharan}, Srinivasan and {Chartas}, George and {Chesley}, Steven R. and {Chu}, You-Hua and {Cinabro}, David and {Claire}, Mark W. and {Claver}, Charles F. and {Clowe}, Douglas and {Connolly}, A.~J. and {Cook}, Kem H. and {Cooke}, Jeff and {Cooray}, Asantha and {Covey}, Kevin R. and {Culliton}, Christopher S. and {de Jong}, Roelof and {de Vries}, Willem H. and {Debattista}, Victor P. and {Delgado}, Francisco and {Dell'Antonio}, Ian P. and {Dhital}, Saurav and {Di Stefano}, Rosanne and {Dickinson}, Mark and {Dilday}, Benjamin and {Djorgovski}, S.~G. and {Dobler}, Gregory and {Donalek}, Ciro and {Dubois-Felsmann}, Gregory and {Durech}, Josef and {Eliasdottir}, Ardis and {Eracleous}, Michael and {Eyer}, Laurent and {Falco}, Emilio E. and {Fan}, Xiaohui and {Fassnacht}, Christopher D. and {Ferguson}, Harry C. and {Fernandez}, Yanga R. and {Fields}, Brian D. and {Finkbeiner}, Douglas and {Figueroa}, Eduardo E. and {Fox}, Derek B. and {Francke}, Harold and {Frank}, James S. and {Frieman}, Josh and {Fromenteau}, Sebastien and {Furqan}, Muhammad and {Galaz}, Gaspar and {Gal-Yam}, A. and {Garnavich}, Peter and {Gawiser}, Eric and {Geary}, John and {Gee}, Perry and {Gibson}, Robert R. and {Gilmore}, Kirk and {Grace}, Emily A. and {Green}, Richard F. and {Gressler}, William J. and {Grillmair}, Carl J. and {Habib}, Salman and {Haggerty}, J.~S. and {Hamuy}, Mario and {Harris}, Alan W. and {Hawley}, Suzanne L. and {Heavens}, Alan F. and {Hebb}, Leslie and {Henry}, Todd J. and {Hileman}, Edward and {Hilton}, Eric J. and {Hoadley}, Keri and {Holberg}, J.~B. and {Holman}, Matt J. and {Howell}, Steve B. and {Infante}, Leopoldo and {Ivezic}, Zeljko and {Jacoby}, Suzanne H. and {Jain}, Bhuvnesh and {R} and {Jedicke} and {Jee}, M. James and {Garrett Jernigan}, J. and {Jha}, Saurabh W. and {Johnston}, Kathryn V. and {Jones}, R. Lynne and {Juric}, Mario and {Kaasalainen}, Mikko and {Styliani} and {Kafka} and {Kahn}, Steven M. and {Kaib}, Nathan A. and {Kalirai}, Jason and {Kantor}, Jeff and {Kasliwal}, Mansi M. and {Keeton}, Charles R. and {Kessler}, Richard and {Knezevic}, Zoran and {Kowalski}, Adam and {Krabbendam}, Victor L. and {Krughoff}, K. Simon and {Kulkarni}, Shrinivas and {Kuhlman}, Stephen and {Lacy}, Mark and {Lepine}, Sebastien and {Liang}, Ming and {Lien}, Amy and {Lira}, Paulina and {Long}, Knox S. and {Lorenz}, Suzanne and {Lotz}, Jennifer M. and {Lupton}, R.~H. and {Lutz}, Julie and {Macri}, Lucas M. and {Mahabal}, Ashish A. and {Mandelbaum}, Rachel and {Marshall}, Phil and {May}, Morgan and {McGehee}, Peregrine M. and {Meadows}, Brian T. and {Meert}, Alan and {Milani}, Andrea and {Miller}, Christopher J. and {Miller}, Michelle and {Mills}, David and {Minniti}, Dante and {Monet}, David and {Mukadam}, Anjum S. and {Nakar}, Ehud and {Neill}, Douglas R. and {Newman}, Jeffrey A. and {Nikolaev}, Sergei and {Nordby}, Martin and {O'Connor}, Paul and {Oguri}, Masamune and {Oliver}, John and {Olivier}, Scot S. and {Olsen}, Julia K. and {Olsen}, Knut and {Olszewski}, Edward W. and {Oluseyi}, Hakeem and {Padilla}, Nelson D. and {Parker}, Alex and {Pepper}, Joshua and {Peterson}, John R. and {Petry}, Catherine and {Pinto}, Philip A. and {Pizagno}, James L. and {Popescu}, Bogdan and {Prsa}, Andrej and {Radcka}, Veljko and {Raddick}, M. Jordan and {Rasmussen}, Andrew and {Rau}, Arne and {Rho}, Jeonghee and {Rhoads}, James E. and {Richards}, Gordon T. and {Ridgway}, Stephen T. and {Robertson}, Brant E. and {Roskar}, Rok and {Saha}, Abhijit and {Sarajedini}, Ata and {Scannapieco}, Evan and {Schalk}, Terry and {Schindler}, Rafe and {Schmidt}, Samuel},
        title = "{LSST Science Book, Version 2.0}",
      journal = {arXiv e-prints},
         year = 2009,
        month = dec,
          eid = {arXiv:0912.0201},
        pages = {arXiv:0912.0201},
          doi = {10.48550/arXiv.0912.0201},
archivePrefix = {arXiv},
       eprint = {0912.0201},
 primaryClass = {astro-ph.IM},
       adsurl = {https://ui.adsabs.harvard.edu/abs/2009arXiv0912.0201L}
}

@ARTICLE{2025PhRvD.112h3515A,
       author = {{Abdul Karim}, M. and {Aguilar}, J. and {Ahlen}, S. and {Alam}, S. and {Allen}, L. and {Allende Prieto}, C. and {Alves}, O. and {Anand}, A. and {Andrade}, U. and {Armengaud}, E. and {Aviles}, A. and {Bailey}, S. and {Baltay}, C. and {Bansal}, P. and {Bault}, A. and {Behera}, J. and {BenZvi}, S. and {Bianchi}, D. and {Blake}, C. and {Brieden}, S. and {Brodzeller}, A. and {Brooks}, D. and {Buckley-Geer}, E. and {Burtin}, E. and {Calderon}, R. and {Canning}, R. and {Rosell}, A. Carnero and {Carrilho}, P. and {Casas}, L. and {Castander}, F.~J. and {Charles}, M. and {Chaussidon}, E. and {Chaves-Montero}, J. and {Chebat}, D. and {Chen}, X. and {Claybaugh}, T. and {Cole}, S. and {Cooper}, A.~P. and {Cuceu}, A. and {Dawson}, K.~S. and {de la Macorra}, A. and {de Mattia}, A. and {Deiosso}, N. and {Della Costa}, J. and {Demina}, R. and {Dey}, A. and {Dey}, B. and {Ding}, Z. and {Doel}, P. and {Edelstein}, J. and {Eisenstein}, D.~J. and {Elbers}, W. and {Fagrelius}, P. and {Fanning}, K. and {Fern{\'a}ndez-Garc{\'\i}a}, E. and {Ferraro}, S. and {Font-Ribera}, A. and {Forero-Romero}, J.~E. and {Frenk}, C.~S. and {Garcia-Quintero}, C. and {Garrison}, L.~H. and {Gazta{\~n}aga}, E. and {Gil-Mar{\'\i}n}, H. and {Gontcho A Gontcho}, S. and {Gonzalez}, D. and {Gonzalez-Morales}, A.~X. and {Gordon}, C. and {Green}, D. and {Gutierrez}, G. and {Guy}, J. and {Hadzhiyska}, B. and {Hahn}, C. and {He}, S. and {Herbold}, M. and {Herrera-Alcantar}, H.~K. and {Ho}, M.-F. and {Honscheid}, K. and {Howlett}, C. and {Huterer}, D. and {Ishak}, M. and {Juneau}, S. and {Kamble}, N.~V. and {Kara{\c{c}}ayl{\i}}, N.~G. and {Kehoe}, R. and {Kent}, S. and {Kim}, A.~G. and {Kirkby}, D. and {Kisner}, T. and {Koposov}, S.~E. and {Kremin}, A. and {Krolewski}, A. and {Lahav}, O. and {Lamman}, C. and {Landriau}, M. and {Lang}, D. and {Lasker}, J. and {Le Goff}, J.~M. and {Le Guillou}, L. and {Leauthaud}, A. and {Levi}, M.~E. and {Li}, Q. and {Li}, T.~S. and {Lodha}, K. and {Lokken}, M. and {Lozano-Rodr{\'\i}guez}, F. and {Magneville}, C. and {Manera}, M. and {Martini}, P. and {Matthewson}, W.~L. and {Meisner}, A. and {Mena-Fern{\'a}ndez}, J. and {Menegas}, A. and {Mergulh{\~a}o}, T. and {Miquel}, R. and {Moustakas}, J. and {Mu{\~n}oz-Guti{\'e}rrez}, A. and {Mu{\~n}oz-Santos}, D. and {Myers}, A.~D. and {Nadathur}, S. and {Naidoo}, K. and {Napolitano}, L. and {Newman}, J.~A. and {Niz}, G. and {Noriega}, H.~E. and {Paillas}, E. and {Palanque-Delabrouille}, N. and {Pan}, J. and {Peacock}, J.~A. and {Pellejero Ibanez}, M. and {Percival}, W.~J. and {P{\'e}rez-Fern{\'a}ndez}, A. and {P{\'e}rez-R{\`a}fols}, I. and {Pieri}, M.~M. and {Poppett}, C. and {Prada}, F. and {Rabinowitz}, D. and {Raichoor}, A. and {Ram{\'\i}rez-P{\'e}rez}, C. and {Rashkovetskyi}, M. and {Ravoux}, C. and {Rich}, J. and {Rocher}, A. and {Rockosi}, C. and {Rohlf}, J. and {Rom{\'a}n-Herrera}, J.~O. and {Ross}, A.~J. and {Rossi}, G. and {Ruggeri}, R. and {Ruhlmann-Kleider}, V. and {Samushia}, L. and {Sanchez}, E. and {Sanders}, N. and {Schlegel}, D. and {Schubnell}, M. and {Seo}, H. and {Shafieloo}, A. and {Sharples}, R. and {Silber}, J. and {Sinigaglia}, F. and {Sprayberry}, D. and {Tan}, T. and {Tarl{\'e}}, G. and {Taylor}, P. and {Turner}, W. and {Ure{\~n}a-L{\'o}pez}, L.~A. and {Vaisakh}, R. and {Valdes}, F. and {Valogiannis}, G. and {Vargas-Maga{\~n}a}, M. and {Verde}, L. and {Walther}, M. and {Weaver}, B.~A. and {Weinberg}, D.~H. and {White}, M. and {Wolfson}, M. and {Y{\`e}che}, C. and {Yu}, J. and {Zaborowski}, E.~A. and {Zarrouk}, P. and {Zhai}, Z. and {Zhang}, H. and {Zhao}, C. and {Zhao}, G.~B. and {Zhou}, R. and {Zou}, H. and {DESI Collaboration}},
        title = "{DESI DR2 results. II. Measurements of baryon acoustic oscillations and cosmological constraints}",
      journal = {\prd},
         year = 2025,
        month = oct,
       volume = {112},
       number = {8},
          eid = {083515},
        pages = {083515},
          doi = {10.1103/tr6y-kpc6},
archivePrefix = {arXiv},
       eprint = {2503.14738},
 primaryClass = {astro-ph.CO},
       adsurl = {https://ui.adsabs.harvard.edu/abs/2025PhRvD.112h3515A}
}

@article{BOSS:2016hvq,
    author = "Beutler, Florian and others",
    collaboration = "BOSS",
    title = "{The clustering of galaxies in the completed SDSS-III Baryon Oscillation Spectroscopic Survey: baryon acoustic oscillations in the Fourier space}",
    eprint = "1607.03149",
    archivePrefix = "arXiv",
    primaryClass = "astro-ph.CO",
    doi = "10.1093/mnras/stw2373",
    journal = "Mon. Not. Roy. Astron. Soc.",
    volume = "464",
    number = "3",
    pages = "3409--3430",
    year = "2017"
}

@article{li2026madevolve,
  title={MadEvolve: evolutionary optimization of cosmological algorithms with large language models},
  author={Li, Tianyi and Zang, Shihui and M{\"u}nchmeyer, Moritz},
  journal={Machine Learning: Science and Technology},
  volume={7},
  number={4},
  pages={045026},
  year={2026},
  publisher={IOP Publishing}
}

@article{Modi:2018cfi,
    author = "Modi, Chirag and Feng, Yu and Seljak, Uros",
    title = "{Cosmological Reconstruction From Galaxy Light: Neural Network Based Light-Matter Connection}",
    eprint = "1805.02247",
    archivePrefix = "arXiv",
    primaryClass = "astro-ph.CO",
    doi = "10.1088/1475-7516/2018/10/028",
    journal = "JCAP",
    volume = "10",
    pages = "028",
    year = "2018"
}

@article{RomeraParedes2024FunSearch,
  title   = {Mathematical discoveries from program search with large language models},
  author  = {Romera-Paredes, Bernardino and Barekatain, Mohammadamin and Novikov, Alexander and Balog, Matej and Kumar, M. Pawan and Dupont, Emilien and Ruiz, Francisco J. R. and Ellenberg, Jordan S. and Wang, Pengming and Fawzi, Omar and Kohli, Pushmeet and Fawzi, Alhussein and others},
  journal = {Nature},
  year    = {2024},
  volume  = {625},
  pages   = {468--475},
  doi     = {10.1038/s41586-023-06924-6}
}

@ARTICLE{2025arXiv250613131N,
       author = {{Novikov}, Alexander and {V{\~{u}}}, Ng{\^a}n and {Eisenberger}, Marvin and {Dupont}, Emilien and {Huang}, Po-Sen and {Wagner}, Adam Zsolt and {Shirobokov}, Sergey and {Kozlovskii}, Borislav and {Ruiz}, Francisco J.~R. and {Mehrabian}, Abbas and {Pawan Kumar}, M. and {See}, Abigail and {Chaudhuri}, Swarat and {Holland}, George and {Davies}, Alex and {Nowozin}, Sebastian and {Kohli}, Pushmeet and {Balog}, Matej},
        title = "{AlphaEvolve: A coding agent for scientific and algorithmic discovery}",
      journal = {arXiv e-prints},
         year = 2025,
        month = jun,
          eid = {arXiv:2506.13131},
        pages = {arXiv:2506.13131},
          doi = {10.48550/arXiv.2506.13131},
archivePrefix = {arXiv},
       eprint = {2506.13131},
 primaryClass = {cs.AI},
       adsurl = {https://ui.adsabs.harvard.edu/abs/2025arXiv250613131N}
}

@ARTICLE{2025arXiv250919349T,
       author = {{Tjarko Lange}, Robert and {Imajuku}, Yuki and {Cetin}, Edoardo},
        title = "{ShinkaEvolve: Towards Open-Ended And Sample-Efficient Program Evolution}",
      journal = {arXiv e-prints},
         year = 2025,
        month = sep,
          eid = {arXiv:2509.19349},
        pages = {arXiv:2509.19349},
          doi = {10.48550/arXiv.2509.19349},
archivePrefix = {arXiv},
       eprint = {2509.19349},
 primaryClass = {cs.CL},
       adsurl = {https://ui.adsabs.harvard.edu/abs/2025arXiv250919349T}
}

@ARTICLE{2025arXiv251014150A,
       author = {{Assump{\c{c}}{\~a}o}, Henrique and {Ferreira}, Diego and {Campos}, Leandro and {Murai}, Fabricio},
        title = "{CodeEvolve: an open source evolutionary coding agent for algorithmic discovery and optimization}",
      journal = {arXiv e-prints},
         year = 2025,
        month = oct,
          eid = {arXiv:2510.14150},
        pages = {arXiv:2510.14150},
          doi = {10.48550/arXiv.2510.14150},
archivePrefix = {arXiv},
       eprint = {2510.14150},
 primaryClass = {cs.AI},
       adsurl = {https://ui.adsabs.harvard.edu/abs/2025arXiv251014150A}
}

@article{DESI:2025fxa,
    author = "Abdul Karim, M. and others",
    collaboration = "DESI",
    title = "{Data Release 1 of the Dark Energy Spectroscopic Instrument}",
    eprint = "2503.14745",
    archivePrefix = "arXiv",
    primaryClass = "astro-ph.CO",
    reportNumber = "FERMILAB-PUB-25-0163-PPD",
    doi = "10.3847/1538-3881/ae4c43",
    journal = "Astron. J.",
    volume = "171",
    number = "5",
    pages = "285",
    year = "2026"
}

@article{Mouret2015MAPElites,
    author = "Mouret, Jean-Baptiste and Clune, Jeff",
    title = "{Illuminating search spaces by mapping elites}",
    eprint = "1504.04909",
    archivePrefix = "arXiv",
    primaryClass = "cs.AI",
    year = "2015"
}

@article{Kingma2014Adam,
    author = "Kingma, Diederik P. and Ba, Jimmy",
    title = "{Adam: A Method for Stochastic Optimization}",
    eprint = "1412.6980",
    archivePrefix = "arXiv",
    primaryClass = "cs.LG",
    year = "2014"
}

@article{Auer2002UCB,
    author = "Auer, Peter and Cesa-Bianchi, Nicol{\`o} and Fischer, Paul",
    title = "{Finite-time analysis of the multiarmed bandit problem}",
    journal = "Machine Learning",
    volume = "47",
    number = "2-3",
    pages = "235--256",
    year = "2002"
}

@misc{Bradbury2018JAX,
    author = "Bradbury, James and Frostig, Roy and Hawkins, Peter and Johnson, Matthew James and Leary, Chris and Maclaurin, Dougal and Necula, George and Paszke, Adam and VanderPlas, Jake and Wanderman-Milne, Skye and Zhang, Qiao",
    title = "{JAX: composable transformations of Python+NumPy programs}",
    year = "2018",
    howpublished = "\url{http://github.com/jax-ml/jax}"
}

@article{Seo:2007ns,
    author = "Seo, Hee-Jong and Eisenstein, Daniel J.",
    title = "{Improved forecasts for the baryon acoustic oscillations and cosmological distance scale}",
    eprint = "astro-ph/0701079",
    archivePrefix = "arXiv",
    doi = "10.1086/519549",
    journal = "Astrophys. J.",
    volume = "665",
    pages = "14--24",
    year = "2007"
}

@article{Rashkovetskyi:2024eik,
    author = "Rashkovetskyi, M. and others",
    title = "{Semi-analytical covariance matrices for two-point correlation function for DESI 2024 data}",
    eprint = "2404.03007",
    archivePrefix = "arXiv",
    primaryClass = "astro-ph.CO",
    reportNumber = "FERMILAB-PUB-24-0161-PPD",
    doi = "10.1088/1475-7516/2025/01/145",
    journal = "JCAP",
    volume = "01",
    pages = "145",
    year = "2025"
}

@article{Bouchet:1994xp,
    author = "Bouchet, F. R. and Colombi, S. and Hivon, E. and Juszkiewicz, R.",
    title = "{Perturbative Lagrangian approach to gravitational instability}",
    eprint = "astro-ph/9406013",
    archivePrefix = "arXiv",
    reportNumber = "FERMILAB-PUB-94-168-A",
    journal = "Astron. Astrophys.",
    volume = "296",
    pages = "575",
    year = "1995"
}

@article{Scoccimarro:1997gr,
    author = "Scoccimarro, Roman",
    title = "{Transients from initial conditions: a perturbative analysis}",
    eprint = "astro-ph/9711187",
    archivePrefix = "arXiv",
    reportNumber = "CITA-97-42",
    doi = "10.1046/j.1365-8711.1998.01845.x",
    journal = "Mon. Not. Roy. Astron. Soc.",
    volume = "299",
    pages = "1097",
    year = "1998"
}

@article{DESI:2024cru,
    author = "Paillas, E. and others",
    collaboration = "DESI",
    title = "{Optimal reconstruction of baryon acoustic oscillations for DESI 2024}",
    eprint = "2404.03005",
    archivePrefix = "arXiv",
    primaryClass = "astro-ph.CO",
    reportNumber = "FERMILAB-PUB-24-0162-PPD",
    doi = "10.1088/1475-7516/2025/01/142",
    journal = "JCAP",
    volume = "01",
    pages = "142",
    year = "2025"
}

@article{Parker:2026vfe,
    author = "Parker, Liam and Seljak, Uro{\v{s}} and Bayer, Adrian E. and Feder, Richard and Valcin, David",
    title = "{Field-Level Baryon Acoustic Oscillation Reconstruction of the DESI DR1 Luminous Red Galaxies with Linear Field Transformer (LiFT)}",
    eprint = "2609.14862",
    archivePrefix = "arXiv",
    primaryClass = "astro-ph.CO",
    month = "9",
    year = "2026"
}

@article{Chen:2024tfp,
    author = "Chen, Shi-Fan and others",
    title = "{Baryon acoustic oscillation theory and modelling systematics for the DESI 2024 results}",
    eprint = "2402.14070",
    archivePrefix = "arXiv",
    primaryClass = "astro-ph.CO",
    doi = "10.1093/mnras/stae2090",
    journal = "Mon. Not. Roy. Astron. Soc.",
    volume = "534",
    number = "1",
    pages = "544--574",
    year = "2024"
}

@article{Zang:2026xor,
    author = "Zang, Shi-Hui and Zhu, Hong-Ming and Mao, Tian-Xiang and Pen, Ue-Li",
    title = "{NERV: Neural-network Enhanced Reconstruction of the UniVerse with Application to Baryon Acoustic Oscillations in the BOSS DR12 Galaxy Sample}",
    eprint = "2609.15943",
    archivePrefix = "arXiv",
    primaryClass = "astro-ph.CO",
    month = "9",
    year = "2026"
}

@article{DESI:2024mwx,
    author = "Adame, A. G. and others",
    collaboration = "DESI",
    title = "{DESI 2024 VI: cosmological constraints from the measurements of baryon acoustic oscillations}",
    eprint = "2404.03002",
    archivePrefix = "arXiv",
    primaryClass = "astro-ph.CO",
    reportNumber = "FERMILAB-PUB-24-0154-PPD",
    doi = "10.1088/1475-7516/2025/02/021",
    journal = "JCAP",
    volume = "02",
    pages = "021",
    year = "2025"
}

@article{DES:2024jxu,
    author = "Abbott, T. M. C. and others",
    collaboration = "DES",
    title = "{The Dark Energy Survey: Cosmology Results with {\ensuremath{\sim}}1500 New High-redshift Type Ia Supernovae Using the Full 5 yr Data Set}",
    eprint = "2401.02929",
    archivePrefix = "arXiv",
    primaryClass = "astro-ph.CO",
    reportNumber = "FERMILAB-PUB-23-0821-PPD, DES-2023-805",
    doi = "10.3847/2041-8213/ad6f9f",
    journal = "Astrophys. J. Lett.",
    volume = "973",
    number = "1",
    pages = "L14",
    year = "2024"
}

@article{ACT:2023kun,
    author = "Madhavacheril, Mathew S. and others",
    collaboration = "ACT",
    title = "{The Atacama Cosmology Telescope: DR6 Gravitational Lensing Map and Cosmological Parameters}",
    eprint = "2304.05203",
    archivePrefix = "arXiv",
    primaryClass = "astro-ph.CO",
    reportNumber = "FERMILAB-PUB-23-206-PPD",
    doi = "10.3847/1538-4357/acff5f",
    journal = "Astrophys. J.",
    volume = "962",
    number = "2",
    pages = "113",
    year = "2024"
}

@article{Rosenberg:2022sdy,
    author = "Rosenberg, Erik and Gratton, Steven and Efstathiou, George",
    title = "{CMB power spectra and cosmological parameters from Planck PR4 with CamSpec}",
    eprint = "2205.10869",
    archivePrefix = "arXiv",
    primaryClass = "astro-ph.CO",
    doi = "10.1093/mnras/stac2744",
    journal = "Mon. Not. Roy. Astron. Soc.",
    volume = "517",
    number = "3",
    pages = "4620--4636",
    year = "2022"
}

@article{Brout:2022vxf,
    author = "Brout, Dillon and others",
    title = "{The Pantheon+ Analysis: Cosmological Constraints}",
    eprint = "2202.04077",
    archivePrefix = "arXiv",
    primaryClass = "astro-ph.CO",
    doi = "10.3847/1538-4357/ac8e04",
    journal = "Astrophys. J.",
    volume = "938",
    number = "2",
    pages = "110",
    year = "2022"
}

@article{Rubin:2023jdq,
    author = "Rubin, David and others",
    title = "{Union Through UNITY: Cosmology with 2,000 SNe Using a Unified Bayesian Framework}",
    eprint = "2311.12098",
    archivePrefix = "arXiv",
    primaryClass = "astro-ph.CO",
    doi = "10.3847/1538-4357/adc0a5",
    journal = "Astrophys. J.",
    volume = "986",
    number = "2",
    pages = "231",
    year = "2025"
}

@article{Hartlap:2006kj,
    author = "Hartlap, J. and Simon, Patrick and Schneider, P.",
    title = "{Why your model parameter confidences might be too optimistic: Unbiased estimation of the inverse covariance matrix}",
    eprint = "astro-ph/0608064", archivePrefix = "arXiv",
    doi = "10.1051/0004-6361:20066170",
    journal = "Astron. Astrophys.", volume = "464", pages = "399", year = "2007"
}

@article{Percival:2013sga,
    author = "Percival, Will J. and others",
    title = "{The Clustering of Galaxies in the SDSS-III Baryon Oscillation Spectroscopic Survey: Including covariance matrix errors}",
    eprint = "1312.4841", archivePrefix = "arXiv", primaryClass = "astro-ph.CO",
    doi = "10.1093/mnras/stu112",
    journal = "Mon. Not. Roy. Astron. Soc.", volume = "439", number = "3", pages = "2531--2541", year = "2014"
}

@article{Babic:2022dws,
    author = "Babi\'c, Ivana and Schmidt, Fabian and Tucci, Beatriz",
    title = "{BAO scale inference from biased tracers using the EFT likelihood}",
    eprint = "2203.06177",
    archivePrefix = "arXiv",
    primaryClass = "astro-ph.CO",
    doi = "10.1088/1475-7516/2022/08/007",
    journal = "JCAP",
    volume = "08",
    number = "08",
    pages = "007",
    year = "2022"
}

@article{Babic:2024wph,
    author = "Babi{\'c}, Ivana and Schmidt, Fabian and Tucci, Beatriz",
    title = "{Straightening the ruler: field-level inference of the BAO scale with LEFTfield}",
    eprint = "2407.01524",
    archivePrefix = "arXiv",
    primaryClass = "astro-ph.CO",
    doi = "10.1088/1475-7516/2025/11/066",
    journal = "JCAP",
    volume = "11",
    pages = "066",
    year = "2025"
}

@article{Hada:2018fde,
    author = "Hada, Ryuichiro and Eisenstein, Daniel J.",
    title = "{An iterative reconstruction of cosmological initial density fields}",
    eprint = "1804.04738",
    archivePrefix = "arXiv",
    primaryClass = "astro-ph.CO",
    doi = "10.1093/mnras/sty1203",
    journal = "Mon. Not. Roy. Astron. Soc.",
    volume = "478",
    number = "2",
    pages = "1866--1874",
    year = "2018"
}

@article{Padmanabhan:2012hf,
    author = "Padmanabhan, Nikhil and Xu, Xiaoying and Eisenstein, Daniel J. and Scalzo, Richard and Cuesta, Antonio J. and Mehta, Kushal T. and Kazin, Eyal",
    title = "{A 2 per cent distance to $z$=0.35 by reconstructing baryon acoustic oscillations - I. Methods and application to the Sloan Digital Sky Survey}",
    eprint = "1202.0090",
    archivePrefix = "arXiv",
    primaryClass = "astro-ph.CO",
    doi = "10.1111/j.1365-2966.2012.21888.x",
    journal = "Mon. Not. Roy. Astron. Soc.",
    volume = "427",
    number = "3",
    pages = "2132--2145",
    year = "2012"
}

@article{Seo:2009fp,
    author = "Seo, Hee-Jong and Eckel, Jonathan and Eisenstein, Daniel J. and Mehta, Kushal and Metchnik, Marc and Padmanabhan, Nikhil and Pinto, Phillip and Takahashi, Ryuichi and White, Martin and Xu, Xiaoying",
    title = "{High-Precision Predictions for the Acoustic Scale in the Non-Linear Regime}",
    eprint = "0910.5005",
    archivePrefix = "arXiv",
    primaryClass = "astro-ph.CO",
    doi = "10.1088/0004-637X/720/2/1650",
    journal = "Astrophys. J.",
    volume = "720",
    pages = "1650--1667",
    year = "2010"
}

@article{Monaco:1999ps,
    author = "Monaco, Pierluigi and Efstathiou, George",
    title = "{Reconstruction of cosmological initial conditions from galaxy redshift catalogs}",
    eprint = "astro-ph/9902119",
    archivePrefix = "arXiv",
    doi = "10.1046/j.1365-8711.1999.02747.x",
    journal = "Mon. Not. Roy. Astron. Soc.",
    volume = "308",
    pages = "763",
    year = "1999"
}

@article{Zaroubi:1994mx,
    author = "Zaroubi, S. and Hoffman, Y. and Fisher, K. B. and Lahav, O.",
    title = "{Wiener Reconstruction of The Large Scale Structure}",
    eprint = "astro-ph/9410080",
    archivePrefix = "arXiv",
    doi = "10.1086/176070",
    journal = "Astrophys. J.",
    volume = "449",
    pages = "446--459",
    year = "1995"
}

@article{PFSTeam:2012fqu,
    author = "Takada, Masahiro and Ellis, Richard S. and Chiba, Masashi and others",
    collaboration = "PFS Team",
    title = "{Extragalactic science, cosmology, and Galactic archaeology with the Subaru Prime Focus Spectrograph}",
    eprint = "1206.0737",
    archivePrefix = "arXiv",
    primaryClass = "astro-ph.CO",
    doi = "10.1093/pasj/pst019",
    journal = "Publ. Astron. Soc. Jap.",
    volume = "66",
    number = "1",
    pages = "R1",
    year = "2014"
}

@article{EUCLID:2011zbd,
    author = "Laureijs, R. and others",
    collaboration = "EUCLID",
    title = "{Euclid Definition Study Report}",
    eprint = "1110.3193",
    archivePrefix = "arXiv",
    primaryClass = "astro-ph.CO",
    reportNumber = "ESA-SRE(2011)12",
    month = "10",
    year = "2011"
}

@article{SPHEREx:2014bgr,
    author = "Dor{\'e}, Olivier and others",
    collaboration = "SPHEREx",
    title = "{Cosmology with the SPHEREX All-Sky Spectral Survey}",
    eprint = "1412.4872",
    archivePrefix = "arXiv",
    primaryClass = "astro-ph.CO",
    month = "12",
    year = "2014"
}

@article{Dewdney:2009tmd,
    author = "Dewdney, Peter E. and Hall, Peter J. and Schilizzi, Richard T. and Lazio, T. Joseph L. W.",
    title = "{The Square Kilometre Array}",
    doi = "10.1109/JPROC.2009.2021005",
    journal = "Proceedings of the IEEE",
    volume = "97",
    number = "8",
    pages = "1482--1496",
    month = "8",
    year = "2009"
}

@article{Spergel:2013tha,
    author = "Spergel, D. and others",
    title = "{Wide-Field InfraRed Survey Telescope-Astrophysics Focused Telescope Assets WFIRST-AFTA Final Report}",
    eprint = "1305.5422",
    archivePrefix = "arXiv",
    primaryClass = "astro-ph.IM",
    month = "5",
    year = "2013"
}

@article{Cohn:2015ljb,
    author = "Cohn, J. D. and White, Martin and Chang, Tzu-Ching and Holder, Gil and Padmanabhan, Nikhil and Dor{\'e}, Olivier",
    title = "{Combining galaxy and 21-cm surveys}",
    eprint = "1511.07377",
    archivePrefix = "arXiv",
    primaryClass = "astro-ph.CO",
    doi = "10.1093/mnras/stw108",
    journal = "Mon. Not. Roy. Astron. Soc.",
    volume = "457",
    number = "2",
    pages = "2068--2077",
    year = "2016"
}

@article{Torrado:2020dgo,
    author = "Torrado, Jesus and Lewis, Antony",
    title = "{Cobaya: Code for Bayesian Analysis of hierarchical physical models}",
    eprint = "2005.05290",
    archivePrefix = "arXiv",
    primaryClass = "astro-ph.IM",
    reportNumber = "TTK-20-15",
    doi = "10.1088/1475-7516/2021/05/057",
    journal = "JCAP",
    volume = "05",
    pages = "057",
    year = "2021"
}

@article{Lewis:2002ah,
    author = "Lewis, Antony and Bridle, Sarah",
    title = "{Cosmological parameters from CMB and other data: A Monte Carlo approach}",
    eprint = "astro-ph/0205436",
    archivePrefix = "arXiv",
    doi = "10.1103/PhysRevD.66.103511",
    journal = "Phys. Rev. D",
    volume = "66",
    pages = "103511",
    year = "2002"
}

@article{Lewis:2013hha,
    author = "Lewis, Antony",
    title = "{Efficient sampling of fast and slow cosmological parameters}",
    eprint = "1304.4473",
    archivePrefix = "arXiv",
    primaryClass = "astro-ph.CO",
    doi = "10.1103/PhysRevD.87.103529",
    journal = "Phys. Rev. D",
    volume = "87",
    number = "10",
    pages = "103529",
    year = "2013"
}

@article{Lewis:1999bs,
    author = "Lewis, Antony and Challinor, Anthony and Lasenby, Anthony",
    title = "{Efficient computation of CMB anisotropies in closed FRW models}",
    eprint = "astro-ph/9911177",
    archivePrefix = "arXiv",
    doi = "10.1086/309179",
    journal = "Astrophys. J.",
    volume = "538",
    pages = "473--476",
    year = "2000"
}

@article{Bayer:2022vid,
    author = "Bayer, Adrian E. and Modi, Chirag and Ferraro, Simone",
    title = "{Joint velocity and density reconstruction of the Universe with nonlinear differentiable forward modeling}",
    eprint = "2210.15649",
    archivePrefix = "arXiv",
    primaryClass = "astro-ph.CO",
    doi = "10.1088/1475-7516/2023/06/046",
    journal = "JCAP",
    volume = "06",
    pages = "046",
    year = "2023"
}

@article{bayer2025robust,
    author = "Bayer, Adrian E. and Villaescusa-Navarro, Francisco and Sharief, Sammy and Teyssier, Romain and Garrison, Lehman H. and Perreault-Levasseur, Laurence and Bryan, Greg L. and Gatti, Marco and Visbal, Eli",
    title = "{Field-level Comparison and Robustness Analysis of Cosmological N-body Simulations}",
    eprint = "2505.13620",
    archivePrefix = "arXiv",
    primaryClass = "astro-ph.CO",
    doi = "10.3847/1538-4357/adef4e",
    journal = "ApJ",
    volume = "989",
    number = "2",
    pages = "207",
    year = "2025"
}

@article{Bayer:2026iuq,
    author = "Bayer, Adrian E. and Eisenstein, Daniel J. and Parker, Liam",
    title = "{DESIgning the Multimodal Cosmos: constrained realization of CMB lensing, galaxy weak lensing, and kSZ from neural reconstruction of DESI DR1 LRGs}",
    eprint = "2612.13687",
    archivePrefix = "arXiv",
    primaryClass = "astro-ph.CO",
    month = "12",
    year = "2026"
}

@article{Modi:2023llw,
    author = "Modi, Chirag and Pandey, Shivam and Ho, Matthew and Hahn, ChangHoon and R\'egaldo-Saint Blancard, Bruno and Wandelt, Benjamin",
    title = "{Sensitivity Analysis of Simulation-Based Inference for Galaxy Clustering}",
    eprint = "2309.15071",
    archivePrefix = "arXiv",
    primaryClass = "astro-ph.CO",
    doi = "10.1093/mnras/stae2473",
    journal = "Mon. Not. Roy. Astron. Soc.",
    volume = "536",
    number = "1",
    pages = "254--265",
    year = "2024"
}

@article{Jasche2013,
  author = {Jasche, Jens and Wandelt, Benjamin D.},
  title = {Bayesian physical reconstruction of initial conditions from large-scale structure surveys},
  journal = {Mon. Not. Roy. Astron. Soc.}, volume = {432}, number = {2}, pages = {894--913}, year = {2013},
  doi = {10.1093/mnras/stt449}, eprint = {1203.3639}, archivePrefix = {arXiv}, primaryClass = {astro-ph.CO}
}

@article{Seljak2017Optimal,
  author = {Seljak, Uro{\v{s}} and Aslanyan, Grigor and
            Feng, Yu and Modi, Chirag},
  title = {Towards optimal extraction of cosmological information from nonlinear data},
  journal = {JCAP}, volume = {12}, pages = {009}, year = {2017},
  doi = {10.1088/1475-7516/2017/12/009},
  eprint = {1706.06645}, archivePrefix = {arXiv}, primaryClass = {astro-ph.CO}
}

@article{Schmidt:2018bkr,
    author = "Schmidt, Fabian and Elsner, Franz and Jasche, Jens and Nguyen, Nhat Minh and Lavaux, Guilhem",
    title = "{A rigorous EFT-based forward model for large-scale structure}",
    eprint = "1808.02002",
    archivePrefix = "arXiv",
    primaryClass = "astro-ph.CO",
    doi = "10.1088/1475-7516/2019/01/042",
    journal = "JCAP",
    volume = "01",
    pages = "042",
    year = "2019"
}

@article{Kostic:2022vok,
    author = "Kosti\'c, Andrija and Nguyen, Nhat-Minh and Schmidt, Fabian and Reinecke, Martin",
    title = "{Consistency tests of field level inference with the EFT likelihood}",
    eprint = "2212.07875",
    archivePrefix = "arXiv",
    primaryClass = "astro-ph.CO",
    doi = "10.1088/1475-7516/2023/07/063",
    journal = "JCAP",
    volume = "07",
    pages = "063",
    year = "2023"
}

@article{Nguyen:2024yth,
    author = "Nguyen, Nhat-Minh and Schmidt, Fabian and Tucci, Beatriz and Reinecke, Martin and Kosti\'c, Andrija",
    title = "{How Much Information Can Be Extracted from Galaxy Clustering at the Field Level?}",
    eprint = "2403.03220",
    archivePrefix = "arXiv",
    primaryClass = "astro-ph.CO",
    reportNumber = "LCTP-24-05",
    doi = "10.1103/PhysRevLett.133.221006",
    journal = "Phys. Rev. Lett.",
    volume = "133",
    number = "22",
    pages = "221006",
    year = "2024"
}

@article{Doeser2024Emulator,
  author = {Doeser, Ludvig and Jamieson, Drew and Stopyra, Stephen and
            Lavaux, Guilhem and Leclercq, Florent and Jasche, Jens},
  title = {Bayesian Inference of Initial Conditions from Non-Linear
           Cosmic Structures using Field-Level Emulators},
  journal = {Mon. Not. Roy. Astron. Soc.},
  volume = {535}, pages = {1258--1277}, year = {2024},
  doi = {10.1093/mnras/stae2429},
  eprint = {2312.09271}, archivePrefix = {arXiv}, primaryClass = {astro-ph.CO}
}

@article{ACTPol:2015teu,
    author = "Schaan, Emmanuel and others",
    collaboration = "ACTPol",
    title = "{Evidence for the kinematic Sunyaev-Zel{\textquoteright}dovich effect with the Atacama Cosmology Telescope and velocity reconstruction from the Baryon Oscillation Spectroscopic Survey}",
    eprint = "1510.06442",
    archivePrefix = "arXiv",
    primaryClass = "astro-ph.CO",
    doi = "10.1103/PhysRevD.93.082002",
    journal = "Phys. Rev. D",
    volume = "93",
    number = "8",
    pages = "082002",
    year = "2016"
}

@article{RiedGuachalla2025LRG,
  author = {Ried Guachalla, Bernardita and Schaan, Emmanuel and Hadzhiyska, Boryana and Ferraro, Simone and others},
  title = {Backlighting extended gas halos around luminous red galaxies: Kinematic {Sunyaev--Zel'dovich} effect from {DESI Y1} and {ACT} data},
  journal = {Phys. Rev. D},
  volume = {112},
  number = {10},
  pages = {103512},
  year = {2025},
  doi = {10.1103/lqbj-wcqj},
  eprint = {2503.19870},
  archivePrefix = {arXiv},
  primaryClass = {astro-ph.GA}
}

@article{HoffmanRibak1991,
  author = {Hoffman, Yehuda and Ribak, Erez},
  title = {Constrained Realizations of Gaussian Fields: A Simple Algorithm},
  journal = {Astrophys. J.},
  volume = {380},
  pages = {L5--L8},
  year = {1991},
  url = {https://adsabs.harvard.edu/pdf/1991ApJ...380L...5H}
}

@article{Wang2016ELUCID,
  author = {Wang, Huiyuan and Mo, H. J. and Yang, Xiaohu and Zhang, Youcai and Shi, JingJing and Jing, Y. P. and Liu, Chengze and Li, Shijie and Kang, Xi and Gao, Yang},
  title = {{ELUCID}---Exploring the Local Universe with Reconstructed Initial Density Field. {III}. Constrained Simulation in the {SDSS} Volume},
  journal = {Astrophys. J.},
  volume = {831},
  number = {2},
  pages = {164},
  year = {2016},
  doi = {10.3847/0004-637X/831/2/164},
  eprint = {1608.01763},
  archivePrefix = {arXiv},
  primaryClass = {astro-ph.CO}
}

@article{McAlpine2025Manticore,
  author = {McAlpine, Stuart and Jasche, Jens and Ata, Metin and Lavaux, Guilhem and Stiskalek, Richard and Frenk, Carlos S. and Jenkins, Adrian},
  title = {The {Manticore Project I}: a digital twin of our cosmic neighbourhood from {Bayesian} field-level analysis},
  journal = {Mon. Not. Roy. Astron. Soc.},
  volume = {540},
  number = {1},
  pages = {716--745},
  year = {2025},
  doi = {10.1093/mnras/staf767},
  eprint = {2505.10682},
  archivePrefix = {arXiv},
  primaryClass = {astro-ph.CO}
}

@article{McAlpine2026,
  author = {McAlpine, Stuart and Jasche, Jens and Lavaux, Guilhem and Doeser, Ludvig and Loureiro, Arthur},
  title = {The {Manticore Project II}: Bayesian digital twins of cosmic structure across the {SDSS} and {BOSS} volumes},
  year = {2026}, eprint = {2606.10020}, archivePrefix = {arXiv}, primaryClass = {astro-ph.CO},
  journal = {Mon. Not. Roy. Astron. Soc.},
  volume = {550},
  number = {4},
  pages = {stag1366},
  doi = {10.1093/mnras/stag1366}
}

\end{document}